\documentclass[sigconf,nonacm]{aamas}

\usepackage{amsmath,amsthm,mathtools} 
\usepackage{enumitem}
\usepackage[capitalise,nameinlink]{cleveref}
\usepackage{balance} 

\theoremstyle{acmplain}
\newtheorem{theorem}{Theorem}[section]

\newtheorem{proposition}[theorem]{Proposition}
\newtheorem{lemma}[theorem]{Lemma}
\newtheorem{corollary}[theorem]{Corollary}
\newtheorem{assumption}[theorem]{Assumption}
\theoremstyle{acmdefinition}

\newtheorem{definition}[theorem]{Definition}
\theoremstyle{remark}
\newtheorem{remark}[theorem]{Remark}
\theoremstyle{acmplain}
\crefname{assumption}{Assumption}{Assumptions}
\Crefname{assumption}{Assumption}{Assumptions}
\crefname{remark}{Remark}{Remarks}
\Crefname{remark}{Remark}{Remarks}
\crefname{appendix}{Appendix}{Appendices}
\Crefname{appendix}{Appendix}{Appendices}
\crefname{subappendix}{Appendix}{Appendices}
\Crefname{subappendix}{Appendix}{Appendices}

\setcopyright{none}
\newcommand{\Gx}{G^{\mathrm{xor}}}
\newcommand{\Gph}{G^{\mathrm{ph}}}
\newcommand{\Gb}{G^{\mathrm{blind}}}
\newcommand{\Gor}{G^{\mathrm{or}}}
\newcommand{\Gone}{G^{\mathrm{one}}}
\newcommand{\Gloc}{G^{\mathrm{loc}}}

\newcommand{\ratdeg}{\mathrm{RAT\text{-}deg}}
\newcommand{\bid}[2]{\langle #1,\, #2\rangle}
\newcommand{\G}{\mathcal{G}} 
\newcommand{\OPT}{\mathrm{OPT}}
\newcommand{\ALG}{\mathrm{ALG}}

\title{One Agent Short of Truthful: Near-Optimal Multi-Minded Combinatorial Auctions Beyond VCG}

\author{Latif Eliaz}
\affiliation{%
  \institution{The Open University}
  \country{Israel}}
\email{latife@openu.ac.il}

\author{Rica Gonen}
\affiliation{%
  \institution{The Open University}
  \country{Israel}}
\email{gonenr@openu.ac.il}

\begin{abstract}
For combinatorial auctions with general (multi-minded) bidders, polynomial-time
algorithms achieve an $O(\sqrt m)$-approximation, optimal up to $m^{\eta}$ unless
NP $=$ ZPP. Deterministic truthful mechanisms lag far behind, and the obstacle is
structural: every known polynomial one with a ratio bounded in $n$ and $m$ is
\emph{VCG-based}, maximizing welfare over a fixed range. The best loses a factor of
order $m/\sqrt{\log m}$, and with free disposal no polynomial maximal-in-range
allocation beats $m^{1-\eta}$. Known non-VCG truthful mechanisms handle only
single-minded bidders or multiple copies of each good, or have unbounded ratio.
The smallest relaxation of truthfulness removes this obstacle. We use the
RAT-degree: the least number of other agents whose reports a manipulator must know
for some manipulation to be profitable in some situation and harmful in none.
Truthful mechanisms have degree $n$; at $n-1$ a manipulator must know \emph{every}
other report.

We introduce $\Gph$, a greedy mechanism that serves each bidder at most once, prices
each winner without its own bids, and lets each served bidder keep one low-value
\emph{phantom} bid that blocks and prices others but wins nothing. $\Gph$ is
deterministic, polynomial, individually rational, makes no positive transfers, and
has RAT-degree $n-1$. It is a tight $\sqrt{(2+\varepsilon^2)m}$-approximation,
optimal up to $m^{\eta}$ when $n\ge\sqrt{2m}$. No payment rule makes its allocation truthful, so it is
neither maximal in range nor an affine maximizer.
$\Gph$ sits just outside known lower bounds. It is a priority mechanism, a class
where truthfulness costs $\min(n,m)$, and satisfies every Lavi-Mu'alem-Nisan
axiom except weak IIA. Without phantoms, the
Lehmann-O'Callaghan-Shoham mechanism, applied to XOR multi-minded bidders, satisfies all axioms and has RAT-degree
$n-2$, and no individually rational payment rule
with nonnegative prices that ignore the bidder's own bids raises it. One lemma explains the gap: punishing a manipulator takes two active bids, and the phantom is the
second. 

\end{abstract}

\keywords{combinatorial auctions, greedy mechanisms, mechanism design, truthfulness, RAT-degree, VCG-based mechanisms, maximal in range, manipulation, approximation}

\begin{document}
\maketitle
\pagestyle{plain}
\thispagestyle{plain}

\section{Introduction}\label{sec:intro}

In a combinatorial auction, $m$ indivisible goods are sold to $n$ bidders with
values for bundles. Welfare maximization is NP-hard, and unless NP $=$ ZPP no
polynomial algorithm approximates it within $m^{1/2-\eta}$ for any $\eta>0$
\cite[Thm.~2]{LOS02}; with $k$ copies of each good the bound becomes
$m^{(1-\eta)/(k+1)}$ \cite[Thm.~4]{BGN03}. So VCG is not a practical option. For
\emph{single-minded} bidders, the greedy mechanism of Lehmann, O'Callaghan and
Shoham~\cite{LOS02} (LOS) closes the gap. It scans the bids in decreasing order of
the \emph{score} $v/\sqrt{|s|}$, grants each bid whose goods are still available,
and charges each winner its critical value. It is truthful and
$\sqrt m$-approximate, which is optimal in polynomial time up to an $m^{\eta}$
factor.

\paragraph{The VCG barrier.}
For \emph{multi-minded} bidders, who want one of several bundles, the standard route
to truthfulness is \emph{VCG-based} design \cite{NR07}: maximize the reported
welfare over a range of allocations fixed in advance (\emph{maximal in range}) and
charge VCG payments. The best known deterministic polynomial one loses a factor
$O(m/\sqrt{\log m})$ \cite{HKMT04,DNS06}, and this is no accident: no polynomial
maximal-in-range allocation achieves $m^{1-\eta}$, already for single-minded bidders
and $n\ge m^{1-3\eta/4}$, unless NP $\subseteq$ P/poly \cite{DSS15}. Almost all
known deterministic truthful mechanisms are maximal in range \cite{DRV22}, and none
with polynomial communication has beaten the best maximal-in-range mechanism of its
time \cite{QW24}. The non-VCG truthful mechanisms we know of handle only
single-minded bidders \cite{LOS02,MN08,BKV05,AT01} or several copies of each good
\cite{BGN03,BG15}, or have unbounded ratio, like serial dictatorship
(\cref{rem:sd}). Where the truthful space has been characterized, this degeneracy
is forced: for two bidders, one with a public budget, truthful, individually
rational and Pareto-optimal auctions are VCG or dictatorial
\cite{GL17,LG13,LG14,LG15}. To our knowledge, it is open whether a deterministic
polynomial truthful mechanism for general multi-minded bidders, with one copy of
each good, can leave VCG-based design and keep a ratio bounded in $n$ and $m$
\cite{BG15}.

\paragraph{One agent short of truthful.}
We ask whether the smallest relaxation of truthfulness removes this barrier. Both
founding papers already reach for a knowledge-limited notion: LOS speak of ``limited
or bounded truthfulness'' \cite{LOS02}, and Nisan and Ronen~\cite{NR07} of
\emph{feasibly dominant} actions. We use the RAT-degree~\cite{HST25}. A manipulation
is \emph{safe} if it never lowers the manipulator's utility, and \emph{profitable}
if it sometimes raises it. A mechanism has RAT-degree $k$ if $k$ is the least number
of other agents whose reports, when known, can make some manipulation both. Truthful
mechanisms have degree $n$, and every other mechanism has degree at most $n-1$. So
degree $n-1$ is the strongest guarantee short of truthfulness: a manipulator must
know \emph{every} other report, and an agent missing even one has truth-telling as
its risk-avoiding best response \cite{BST23,HST25}. In multiagent markets a bidder
rarely sees all other bids, so we measure welfare at truthful reports
(\cref{sec:approx}).

Degree $n-1$ alone is cheap: a tiny report-dependent subsidy, or a ``volatile''
override that reads digits of the bids, reaches it (\cref{app:nonmenu}). We
therefore require \emph{offline posted prices}~\cite{BGN03} (\cref{sec:model}): each agent's price for
every bundle depends only on the other agents' reports. By the taxation principle,
a truthful mechanism has them and gives each agent its favorite affordable bundle
\cite{Ham79}, \cite[Thm.~1]{BGN03}. A \emph{menu mechanism} (\cref{def:menu}) keeps
the prices but gives the agent the affordable bundle ranked highest by a fixed
monotone ranking, such as the score. Within this class, for monotone menus, the
degree is a property of the allocation alone (\cref{lem:equiv}).

\paragraph{Main result.}
We introduce $\Gph$, a greedy menu mechanism that is deterministic, polynomial,
individually rational, and makes no positive transfers (\cref{sec:phantom}).
\begin{itemize}[leftmargin=*,nosep]
\item Its RAT-degree is $n-1$ (\cref{thm:gph}).
\item It is a tight $\sqrt{(2+\varepsilon^2)m}$-approximation (\cref{thm:approx-ph}),
which for $n\ge\sqrt{2m}$ matches the polynomial-time limit up to an $m^{\eta}$ factor, and the ratio
of randomized truthful mechanisms \cite{DNS06,LS05} up to a constant.
\item Its allocation is not VCG-based: no payment rule makes it truthful, so it is
neither maximal in range nor an affine maximizer (\cref{cor:notvcg-ph}).
\end{itemize}
Since the bound of \cite{DSS15} is on allocations, relaxing truthfulness alone
cannot rescue a maximal-in-range mechanism; $\Gph$ changes the allocation. In
\cref{tab:landscape}, every known deterministic polynomial truthful mechanism with a
bounded ratio for general bidders and one copy of each good is VCG-based and, for
$n\ge m$, loses almost a factor $m$; one unit of degree less already allows $O(\sqrt m)$.

\paragraph{Contributions.}
\begin{enumerate}[leftmargin=*]
\item \textbf{$\Gx$ and degree $n-2$ (\cref{sec:mechanisms,sec:degree}).} LOS
suggest the natural multi-minded greedy: grant each bidder at most one bundle and
price each winner without its own bids. This mechanism, $\Gx$, is a menu mechanism
ranked by score, a tight $\sqrt{2m}$-approximation (\cref{thm:approx-xor}) and not
VCG-based (\cref{cor:notvcg}); its RAT-degree is exactly $n-2$ (\cref{thm:gxor}).
\item \textbf{Why $n-2$ (\cref{sec:degree}).} Our \emph{rewriting lemma}
(\cref{lem:rewriting}) shows that punishing a safe manipulation needs an adversary
active at two score levels: a high bid keeps known competitors blocked, and a low
one prices or blocks the manipulator. $\Gx$ gives each unknown agent one active bid,
so punishment takes two unknown agents.
\item \textbf{What may change (\cref{sec:towards}).} Payments cannot help: for
score exponent $l>0$, no individually rational menu of nonnegative prices lifts the
allocation of $\Gx$ above $n-2$ (\cref{prop:menu}). Making \emph{every} bid active
($\Gloc$) reaches degree $n-1$, but chains of mutually blocking bids drive its ratio
to $\Theta(m)$ when $n\approx m$ (\cref{prop:gloc}).
\item \textbf{Phantoms (\cref{sec:phantom}).} $\Gph$ lets each served bidder keep
one more active bid: its first later bid that is still available and worth at most
an $\varepsilon$ fraction of its grant. The \emph{phantom} wins nothing but blocks
and prices the other bidders. It is no extra message, but a cheap alternative that
a truthful XOR bidder submits anyway and $\Gx$ discards. It buys the last
unit of degree for the factor $\sqrt{1+\varepsilon^2/2}$.
\item \textbf{Weak IIA (\cref{sec:axioms}).} $\Gx$ satisfies all three axioms of
Lavi, Mu'alem and Nisan~\cite{LMN03,LMN07}: weak IIA, decisiveness, unanimity;
truthful mechanisms that satisfy them have no polynomial ratio in polynomial time,
unless P $=$ NP.
$\Gloc$ and $\Gph$ violate exactly weak IIA (\cref{prop:axioms}), because the second
active bid moves other agents' allocation without changing anyone's value for either
outcome. Whether this is necessary is open.
\item \textbf{The degree--welfare frontier (\cref{sec:frontier}).} Among priority
mechanisms, degree $n$ costs $\min(n,m)$ \cite{BL16}, while $\Gph$ has degree $n-1$
and ratio $\sqrt{(2+\varepsilon^2)m}$; for $n\ge m$ the last unit of degree is worth
a factor of about $\sqrt{m/2}$ (\cref{thm:separation}). Among all polynomial
mechanisms, degrees $0$ to $n-1$ have the same best ratio up to $m^{\eta}$, unless
NP $=$ ZPP (\cref{rem:flat}), so the frontier can step only between $n-1$ and $n$.
Truthful mechanisms with \emph{local} prices have unbounded ratio (\cref{thm:local}).
\end{enumerate}
So $\Gph$ escapes each class lower bound for deterministic truthfulness by the
smallest margin: it is a priority mechanism, satisfies every axiom of \cite{LMN07}
but weak IIA, and is not VCG-based. (General lower bounds need succinct valuations
or bounded communication \cite{DSS15,AKSW20}.)

\paragraph{Related work.}
\emph{Greedy mechanisms.} The greedy mechanism, its $\sqrt m$ guarantee and
sufficient conditions for its truthfulness are due to LOS \cite{LOS02}; see also
\cite{MN08,BKV05,AT01}. Borodin and Lucier bound truthful priority
algorithms~\cite{BL16} and study greedy auctions through the price of
anarchy~\cite{BL10}.
\emph{VCG-based mechanisms.} Truthful VCG-based mechanisms are essentially maximal
in range \cite{NR07}, which have communication \cite{DN07,QW24} and computational
\cite{DSS15} lower bounds; with polynomial communication their best ratio is
$\Theta(m/\log m)$ \cite{QW24}. They achieve $O(\sqrt m)$ for complement-free
valuations \cite[Thm.~5.1]{DNS05}, which exclude multi-minded bidders, and
$O(m/\sqrt{\log m})$ in general by partition bundling \cite{HKMT04,DNS06}; Holzman
et al.\ study bundling as an ex post equilibrium of VCG \cite{HKMT04,HM04}.
\emph{Posted prices.} Posted-price mechanisms are truthful by construction and,
with prices computed from a prior, approximate welfare or revenue
\cite{CHMS10,FGL15,DFKL20}. Bartal, Gonen and Nisan give online and offline versions
for multi-unit auctions \cite{BGN03}; their offline mechanism is the one known
non-maximal-in-range mechanism at the state of the art in a well-studied domain
\cite{DRV22}.
\emph{Characterizations.} Weak monotonicity characterizes deterministic truthfulness
\cite{BCLMNS06}. On rich domains truthful social choice functions are affine
maximizers \cite{Rob79}, and so are truthful combinatorial auctions under IIA-type
axioms \cite{LMN03,LMN07}; see also \cite{DS08}. With public budgets, an anonymity
condition that excludes dictatorships makes truthfulness, individual rationality and
Pareto optimality incompatible \cite{GL13}.
\emph{Relaxed incentives.} Related notions include safe manipulation in voting
\cite{SW14}, obvious manipulations \cite{TM20}, risk-avoiding truthfulness
\cite{BST23}, second-chance mechanisms \cite{NR07}, and algorithmic implementation
in undominated strategies \cite{BLP09}. Hartman et al.\ \cite{HST25} compute the
RAT-degree of single-good auctions (first-price $0$, second-price $n$, first--second
average $n-1$), and reach degree $n-1$ in goods allocation, cake cutting and voting
with \emph{volatile priority} rules that read individual bits of the reports, which
they regard as unnatural; such rules are not menu mechanisms.

\section{Model}\label{sec:model}

\paragraph{Goods, bids, scores.} $M$ is a set of $m$ goods; a \emph{bundle} is a
nonempty subset of $M$. A \emph{bid} is $\beta=\bid{s_\beta}{v_\beta}$ with
$v_\beta>0$. Fix $l\ge0$. The \emph{score} of a bid is
$\sigma(\beta)=v_\beta/|s_\beta|^{l}$.

\paragraph{Agents and free disposal.} Agent $i$ has an \emph{XOR valuation with free
disposal}: a finite list of bids, and for every bundle $S$ the value
\[
v(S)=\max\{v_T:\ \bid{T}{v_T}\text{ is listed},\ T\subseteq S\}\qquad(\max\emptyset=0).
\]
So the agent wants one listed bundle, and extra goods neither help nor hurt. A bid
$\bid{S}{v_S}$ is \emph{redundant} if the list also contains $\bid{T}{v_T}$ with
$T\subsetneq S$ and $v_T\ge v_S$, or another bid on $S$ of at least the same value (one copy of identical bids is kept). Deleting
redundant bids does not change the valuation, and it leaves the unique
\emph{irredundant} list of the valuation, in which every listed bundle $x$ has
$v(x)=v_x$. If awarded $S$ at price $p$, the agent's utility is $v(S)-p$; if awarded
nothing at price $p$, it is $-p$. A report is any finite, possibly empty, list of
bids; it defines a valuation $r$ in the same way, and we write
$\sigma_r(x)=r(x)/|x|^l$. All the mechanisms in this paper delete redundant bids
first, which takes polynomial time; so a report is identified with the valuation it
defines, and the truthful report of $v$ is its irredundant list. A
\emph{single-minded} agent lists a single bundle $s^*$, with value $v^*$.

\paragraph{Welfare.} For reported bids $B$, $\OPT(B)$ is the largest total value of
a feasible allocation: pairwise disjoint bundles, at most one per agent. By free
disposal we may shrink every bundle to a listed subset of the same value, so $\OPT$ is
attained by an allocation in which every agent receives a bundle it bid on. A
mechanism is a $\rho$-approximation if its allocation always has value at least
$\OPT/\rho$. $\OPT$ is exactly what VCG computes on the same bids.

\paragraph{RAT-degree \cite{HST25}.} Fix a mechanism, an agent $i$ with valuation
$v$, a report $b\ne v$, and a set $K$ of \emph{known} agents with fixed reports;
the remaining agents are \emph{unknown}. A \emph{completion} fixes the unknown
agents' reports. Write $u^T$ and $u^D$ for $i$'s utility under $v$ and under $b$.

\begin{definition}
$b$ is \emph{profitable} given $K$ if $u^D>u^T$ at some completion, and
\emph{safe} if $u^D\ge u^T$ at every completion. The mechanism is
\emph{$k$-known-agents safely manipulable} if some instance, agent and $K$ with
$|K|=k$ admit a report that is profitable and safe. Its \emph{RAT-degree} is the
least such $k$, or $n$ if there is none.
\end{definition}

Safe manipulability is monotone in $k$ \cite[Prop.~3.3]{HST25}, so $\ratdeg\ge d$
iff no instance admits a safe profitable report with exactly $d-1$ known agents; a
mechanism is truthful iff its degree is $n$ \cite[Obs.~3.5]{HST25}.

\begin{assumption}\label{ass:main}
\leavevmode
\begin{enumerate}[label=(\alph*),nosep]
\item Declared values may be any positive reals (unbounded).
\item \emph{Genericity.} Bids of equal score are ordered by a fixed rule, and the
RAT-degree is evaluated on profiles (instances and completions) in which no two
bids have equal score.
\end{enumerate}
\end{assumption}
Part (a), standard \cite{LOS02}, is used only by the adversary in our lower bounds
(\cref{lem:mr,thm:gph}); \cref{sec:discussion} discusses value caps. Part (b)
restricts both instances and completions; all completions we construct are generic.

\paragraph{Posted prices and menu mechanisms.}
A mechanism has \emph{offline posted prices} if every agent's price for every bundle
is a function of the other agents' reports alone, as in \cite[Thm.~3]{BGN03}; prices
fixed in advance \cite{HR87,FGL15} or set by earlier purchases
\cite{FGL15,CHMS10,DFKL20} are special cases. By the taxation principle \cite{Ham79},
\cite[Thm.~1]{BGN03}, a mechanism is truthful iff for every bidder $j$ and reports
$v_{-j}$ it (1) fixes a price $p_j(S)$ for every bundle $S$, independent of $v_j$,
which $j$ pays whenever it receives $S$; and (2) gives $j$ a bundle that maximizes
$v_j(S)-p_j(S)$. We keep~(1) and relax~(2).

For an agent $i$, a \emph{menu} $\theta$ is a price $\theta_x\in\mathbb
R\cup\{\infty\}$ for every bundle $x$, where $\theta_x=\infty$ means that $x$ is not
offered, together with a price $\theta_\emptyset\in\mathbb R$ for receiving nothing.
Under a report $r$, a bundle $x$ is \emph{affordable} if $r(x)-\theta_x>-\theta_\emptyset$,
that is, if $r$ prefers $x$ at its price to receiving nothing. A \emph{priced bundle}
is a triple $(x,r(x),\theta_x)$. A \emph{ranking} is a total preorder $\succeq$ on
priced bundles that is \emph{monotone}: raising $r(x)$ or lowering $\theta_x$ never
moves $(x,r(x),\theta_x)$ down; and, in the spirit of free disposal, a subset of the
same value at a price that is no higher ranks at least as high:
$(x',y,\theta')\succeq(x,y,\theta)$ whenever $x'\subseteq x$ and $\theta'\le\theta$.
A \emph{tie order} is an order on bundles, independent of the reports, in which every
bundle precedes its proper supersets.

\begin{definition}[Menu mechanism]\label{def:menu}
A mechanism is a \emph{menu mechanism} if for every agent $i$ there are a menu
function $\theta^i(r_{-i})$, a ranking $\succeq_i$ and a tie order such that at every
report profile $r$:
\begin{enumerate}[label=(M\arabic*),nosep]
\item (\emph{offline posted prices}) if $i$ receives $x$, possibly $x=\emptyset$, it pays
$\theta^i_x(r_{-i})$;
\item (\emph{choice}) $i$ receives the affordable bundle whose priced bundle
$(x,r_i(x),\theta^i_x(r_{-i}))$ is highest under $\succeq_i$, with ties broken by the
tie order, and receives nothing if no bundle is affordable.
\end{enumerate}
\end{definition}

We call a menu \emph{monotone} if $\theta_z\ge\theta_x$ whenever $z\supseteq x$;
\cref{def:menu} does not require this. (M1) is condition~(1). (M2) replaces the maximand of condition~(2) by a fixed
monotone ranking, which sees the agent's report only through its value for the
bundle being ranked, so it cannot read digits of values or prices. Run on reports, a
posted-price mechanism is a menu mechanism ranked by utility; ours rank by score.

\begin{lemma}\label{lem:menufacts}
\leavevmode
\begin{enumerate}[label=(\alph*),nosep]
\item Every truthful mechanism is a menu mechanism ranked by utility $r(x)-\theta_x$,
up to ties \cite{Ham79}, \cite[Thm.~1]{BGN03}.
\item A menu mechanism is individually rational iff $\theta^i_\emptyset\le0$ for all
$i$ and $r_{-i}$, and makes no positive transfers iff every price it charges is
nonnegative. Under both, a loser pays exactly $0$.
\end{enumerate}
\end{lemma}

$\Gx$, $\Gph$ and $\Gloc$ are menu mechanisms ranked by score (\cref{lem:reorder},
\cref{sec:phantom} and \cref{sec:gloc}), with $\theta_\emptyset=0$ and nonnegative prices, so they are
individually rational and make no positive transfers. For monotone menus, payments
carry no information beyond the allocation.

\begin{lemma}[The allocation determines the menu]\label{lem:equiv}
Let two menu mechanisms, with menu functions $\theta$ and $\theta'$, have the same
allocation rule. Suppose that in both, every menu is monotone and no bundle costs
less than receiving nothing ($\theta^i_x\ge\theta^i_\emptyset$, and likewise for
$\theta'$). Then the menus differ by a constant: for every $i$ and $r_{-i}$ there is
an $s$ with $\theta'^i_x=\theta^i_x+s$ for every bundle $x$ and for $x=\emptyset$.
Hence $u^D-u^T$ is the same in both mechanisms at every profile, and they have the
same RAT-degree.
\end{lemma}
\begin{proof}[Proof sketch]
The full proof is in \cref{app:model}. The threshold at which a single bid on $x$
wins is $\theta_x-\theta_\emptyset$, which the allocation determines;
$\theta_\emptyset$ cancels in $u^D-u^T$.
\end{proof}

Under individual rationality and no positive transfers the second hypothesis holds;
so for such menu mechanisms with monotone menus, the degree is a property of the
allocation. For $\Gx$ and $\Gph$ the menu is the critical prices, which are monotone
(\cref{lem:reorder}).

\paragraph{VCG-based mechanisms.} An allocation rule $f$ is \emph{maximal in range}
(MIR) if, for a set $\mathcal R$ of allocations fixed in advance, \linebreak
$f(r)\in\arg\max_{A\in\mathcal R}\sum_jr_j(A_j)$ for every report profile $r$. It is
an \emph{affine maximizer} if
$f(r)\in\arg\max_{A\in\mathcal R}\big[\gamma(A)+\sum_j\omega_jr_j(A_j)\big]$ for
constants $\gamma(A)$ and weights $\omega_j>0$. With VCG payments, respectively
weighted VCG payments, every such allocation is truthful, in every domain
(\cite[Prop.~3.1]{NR07}; for affine maximizers see \cite{LMN03}). Following \cite{DSS15,QW24}, we call these mechanisms \emph{VCG-based}.

\section{The Mechanism $\Gx$}\label{sec:mechanisms}

The \emph{blind} mechanism $\Gb$ runs greedy on all bids and prices each bid against
all other bids, including its owner's; its RAT-degree is $0$ for $l>0$
(\cref{app:nonmenu}). Lehmann et al.~\cite{LOS02} suggest the repair: price each
bid without its owner's other bids, and grant at most one bid per bidder. They do
not analyze the resulting mechanism.

\begin{definition}[$\Gx$]\label{def:gx}
Given bids $B$, the \emph{run} processes $B$ in decreasing score order and maintains
the set of awarded goods and the set of served agents, both initially empty. A bid
$\beta$ of agent $j$ is treated as follows.
\begin{itemize}[nosep,leftmargin=*]
\item If $j$ is unserved and $s_\beta$ is disjoint from the awarded goods, $\beta$ is
\emph{granted}: its goods are awarded to $j$, and $j$ becomes served.
\item If $j$ is unserved and $s_\beta$ intersects with the awarded goods, $\beta$ is
\emph{denied}.
\item If $j$ is served, $\beta$ is \emph{skipped}.
\end{itemize}
A winner $i$ of bundle $x$ pays $\theta_x$: the
least value at which a bid on $x$ would be granted in the run on $B$ with \emph{all of
$i$'s bids deleted}.
\end{definition}

$\Gx$ is polynomial, and on single-minded bidders it is LOS greedy with critical
payments. The granted bids are \emph{active}, and $\G(B)$ is the set of active bids.
In \cref{sec:phantom} we add a second kind of active bid, the \emph{phantom}, and
the structural results below carry over to that run.

\paragraph{Structure.}
Fix the manipulator $i$. A \emph{configuration} $C$ is a set of bids by the other
agents. The \emph{price-score} of a bundle $x$ is
\[
p_x(C)=\max\{\sigma(c):c\in\G(C),\ s_c\cap x\ne\emptyset\}\qquad(\max\emptyset=0).
\]
Bundle $x$ \emph{clears} under a report $r$ if $\sigma_r(x)>p_x(C)$. The
\emph{winner} under $r$ is the clearing bundle listed by $r$ with the highest $\sigma_r$.

\begin{lemma}[Freezing]\label{lem:freeze}
For every threshold $t$, the set of active bids with score $>t$ depends only on the
bids with score $>t$. Consequently, \textup{(F1)} inserting or \textup{(F2)}
deleting a bid of score at most $t$ changes no active bid of score $>t$; and hence
neither does \textup{(F3)} replacing a bid of score at most $t$ by another such bid.
\end{lemma}
\begin{proof}
The run is sequential. Each decision depends only on the goods awarded and the
agents served, which are determined earlier in the order.
\end{proof}

\begin{corollary}[Frozen blockers]\label{cor:frozen}
Suppose $C\to C'$ changes only bids with score below $t$. If $p_y(C)\ge\mu>t$, then
$p_y(C')\ge\mu$.
\end{corollary}

\begin{proposition}\label{prop:price}
$\theta_x=p_x(C)\,|x|^l$. Moreover, a bid $\bid{x}{y}$ of an agent with no other
bids, inserted into $C$, is granted iff $y>\theta_x$.
\end{proposition}
\begin{proof}
By (F1), inserting the bid leaves the active bids above its score unchanged. Its
agent is unserved at its turn, so the bid is granted iff no active bid of $C$ that
intersects with $x$ outranks it.
\end{proof}

By \cref{prop:price}, $\theta_x$ is nondecreasing in $x$: a larger bundle intersects with more
active bids, and $|x|^l$ is nondecreasing. So the menus are monotone.

\begin{lemma}[Reports only reorder]\label{lem:reorder}
Under $\Gx$:
\begin{enumerate}[label=(\alph*),nosep]
\item prices do not depend on $i$'s report;
\item under any report $r$, agent $i$ wins the winner under $r$, and pays its
price;
\item under the truthful report, $i$'s utility is $v(x)-\theta_x>0$ if it wins a
bundle $x$, and $0$ if it wins nothing.
\end{enumerate}
In particular, $\Gx$ is a menu mechanism with the monotone menu $(\theta_x)_x$,
$\theta_\emptyset=0$, ranked by score $\sigma_r(x)$. By \cref{lem:menufacts} it is
individually rational and makes no positive transfers.
\end{lemma}
\begin{proof}[Proof sketch]
The full proof is in \cref{app:degree}. Until $i$'s first grant its bids hold no
goods, so the run agrees with the run on $C$, and by \cref{prop:price} each of $i$'s
bids, in score order, is granted iff it clears; after the first grant $i$'s bids are
skipped. By free disposal the top-scoring affordable bundle is listed, so it is the
winner.
\end{proof}

So a report only chooses \emph{which} bundle is won, never \emph{what} any bundle
costs. The truthful mechanisms of Buchbinder and Gonen~\cite{BG15} have the same
structure but give the buyer its utility-maximizing bundle \cite[Lemma~1]{BG15}; for
$\Gx$ this is not an option, since its menus are mutually consistent only under score
routing (\cref{rem:util}).

\begin{lemma}[Pruning]\label{lem:prune}
Deleting bids that are not active, of any agents, leaves $\G$ unchanged. Hence, for
the reachable price-score vectors, we may assume w.l.o.g.\ that each unknown agent
submits only active bids, that is, at most one bid.
\end{lemma}

The next two lemmas are the adversary's tools. \Cref{app:degree} proves them, and
\cref{lem:prune}; each follows from \cref{lem:freeze} by induction down the order.

\begin{lemma}[Merge and raise]\label{lem:mr}
Let $F$ be a set of active bids whose owners have no other bids, and let
$\sigma^*$ be the largest score in $F$. Replace $F$ by a single bid $f^\dagger$ on
$\bigcup_{f\in F}s_f$, held by one of these owners, of any score $V>\sigma^*$ that
is not in play. Then $f^\dagger$ is granted, and every other bid keeps its status
(granted, denied or skipped). Consequently no price-score decreases, and
only bundles intersecting with $\bigcup_{f\in F}s_f$ can change their price-score.
\end{lemma}

The merged bid may declare a value larger than any value in the original profile;
this is where \cref{ass:main}(a) enters.

\begin{lemma}[Insertion]\label{lem:insert}
Let $C$ be a configuration and $U$ a bundle, and let $\tau$ be a score not in play
such that $U$ is disjoint from the goods of every active bid of $C$ scoring above
$\tau$. If an agent $a$ has no bids, then its bid $c=\bid{U}{\tau|U|^l}$ is granted,
the active bids above $\tau$ are unchanged, and $p_y\ge\tau$ for every bundle $y$
intersecting with $U$.
\end{lemma}

\subsection{Not truthful, and not VCG-based}\label{sec:notvcg}

Lehmann et al.\ observe that greedy is not truthful for multi-minded bidders, whatever
the payments \cite{LOS02}. Their argument applies to every exponent $l$, and it uses
only two cases of a small profile. A \emph{test profile} has goods $a,b$ (and possibly
others), an agent $R$ with the single bid $\bid{\{a\}}{\lambda}$, an agent $i$ with
bids $\bid{\{a,b\}}{x}$ and $\bid{\{b\}}{w}$, where $x>w$, and no other bids. Let
$\sigma_{ab}=x/2^l$ be the score of $i$'s bid on $\{a,b\}$. Under $\Gx$:
\begin{enumerate}[label=(\roman*),nosep]
\item if $\sigma_{ab}<\lambda$, then $i$ receives $\{b\}$: $R$'s bid precedes
$\{a,b\}$ and blocks it, and $i$'s bid on $\{b\}$ intersects with no other bid;
\item if $\sigma_{ab}>\max(\lambda,w)$, then $i$'s bid on $\{a,b\}$ comes first and is
granted, so $i$ receives $\{a,b\}$.
\end{enumerate}

\begin{proposition}[{after \cite{LOS02}}]\label{prop:notruth}
For every $l\ge0$, no payment rule makes truthful an allocation rule that satisfies
(i) and (ii) on test profiles, even for double-minded valuations. In particular, this
holds for $\Gx$ and $\Gb$, and these mechanisms have RAT-degree at most $n-1$ under
every payment rule.
\end{proposition}
\begin{proof}[Proof sketch]
With $T=\lambda2^l$, by (i) and (ii) the type $t_1=(v_{ab},v_b)=(T-\delta,\zeta)$
receives $\{b\}$ and the type $t_2=(T+\delta,w)$ receives $\{a,b\}$, for any small
$\delta,\zeta$ and $\zeta+2\delta<w<\lambda$. Weak monotonicity \cite{BCLMNS06}
requires $t_1(b)-t_1(ab)\ge t_2(b)-t_2(ab)$, that is, $w\le\zeta+2\delta$, a
contradiction. $\Gb$ satisfies (i) and (ii) as well (\cref{app:degree}).
\end{proof}

The allocations of $\Gloc$ and $\Gph$ also satisfy (i) and (ii) (\cref{cor:notvcg-ph}).

\begin{corollary}[Not VCG-based]\label{cor:notvcg}
For every $l\ge0$, an allocation rule that satisfies (i) and (ii) on test profiles,
in particular that of $\Gx$, is neither maximal in range nor an affine maximizer with
positive weights.
\end{corollary}
\begin{proof}
Maximal-in-range allocations and affine maximizers with positive weights are
truthful with (weighted) VCG payments; apply \cref{prop:notruth}.
\end{proof}

\subsection{Approximation}\label{sec:approx}

In this section and in \cref{sec:approx-ph}, $l=1/2$, and $\ALG$ is the value of the
granted bids at truthful reports. This is the welfare under the behavior the degree
certifies: an agent who knows fewer other reports than the degree requires has no
safe profitable deviation, so truth-telling is its risk-avoiding best response
\cite{HST25,BST23}.

\begin{theorem}\label{thm:approx-xor}
For $\Gx$, $\OPT\le\sqrt{2m}\cdot\ALG$, and the ratio $\sqrt{2m}\,(1-o(1))$ is
attained.
\end{theorem}
\begin{proof}[Proof sketch]
The proof (\cref{app:approx}) follows \cite[Thm.~3]{LOS02}; the new ingredient is
the charge for bids skipped by the one-grant rule. Each $\OPT$ bid is charged to a
grant of at least its score: to itself, to its own agent's grant if it was skipped,
or to the first grant intersecting with it if it was denied. A grant $g$ receives at most
$|s_g|$ denial charges and, since $\OPT$ serves its agent once, one skip charge; so
Cauchy--Schwarz bounds the charged value by
$v(g)\sqrt{m(|s_g|+1)/|s_g|}\le\sqrt{2m}\,v(g)$. The factor $2$ arises only when
$g$ is a single good, and the tight family is exactly that case: a top-scoring
singleton whose agent also holds a large, nearly competitive bundle, while a
competitor's bundle is blocked by the same good.
\end{proof}

\section{The RAT-Degree of $\Gx$ Is $n-2$}\label{sec:degree}

\subsection{A safe manipulation with $n-2$ known agents}

\begin{theorem}\label{thm:upper}
For every $l\ge0$ and every $n\ge3$, $\ratdeg(\Gx)\le n-2$.
\end{theorem}
\begin{proof}
Use goods $\{a,b,c\}$ and three agents: the manipulator $i$, one known agent $K$,
and one unknown agent.
Agent $i$ has $v_{\{a\}}=10$ and $v_{\{b\}}=8$.
The known agent $K$ bids $K_1=\bid{\{a\}}{5}$ and $K_2=\bid{\{b,c\}}{12\cdot2^l}$,
of score $12$.
The deviation keeps $\{a\}$ at $10$ and raises $\{b\}$ to $11$, so that $\{b\}$
now outranks $\{a\}$.
Both of $i$'s bundles are singletons, so no score of $i$ depends on $l$.

\emph{Reachable prices.} By \cref{lem:prune} the unknown agent submits one granted
bid $f$, or nothing.
If $K_2$ is granted, then $p_b\ge12$. (Then $K_1$ is skipped by the one-grant
rule, and $p_a$ is set by $f$ alone.)
To deny $K_2$, $f$ must score above $12$ and intersect with $\{b,c\}$. If $b\in s_f$,
then $p_b>12$.
Otherwise $c\in s_f$ and $b\notin s_f$. Then nothing intersects with $\{b\}$, so
$p_b=0$, and $K$ is unserved at $K_1$'s turn. If $a\in s_f$, then $p_a>12$;
otherwise $K_1$ is granted and $p_a=5$.

\emph{Safety.}
If $p_b\ge12$: $\{b\}$ clears under neither report, and both fall through to
$\{a\}$ at the same price (whatever it is), so $u^D=u^T$.
If $p_b=0$ and $p_a>12$: both reports win $\{b\}$ at price $0$.
If $p_b=0$ and $p_a=5$: truth wins $\{a\}$ with $u^T=5$, and the deviation
wins $\{b\}$ with $u^D=8$.
So $u^D\ge u^T$ at every completion.

\emph{Profitability.} The completion $\bid{\{c\}}{13}$ realizes the last case.

\emph{General $n$.} Add $n-3$ known agents, each bidding a tiny value on its own
fresh good. This gives $|K|=1+(n-3)=n-2$.
\end{proof}

The manipulation is not a size-normalization artifact: it simply re-ranks two
disjoint substitutes. It is punished once two agents are unknown: the first bids
$\bid{\{c\}}{13}$, which denies $K_2$, and the second bids $\bid{\{b\}}{9}$. Then
$u^T=5$, while the deviation wins $\{b\}$ at price $9$, so $u^D=-1$. Punishment needs an \emph{unlock}, which
removes $K_2$, and a \emph{price} on $\{b\}$, and $\Gx$ sells each unknown agent
only one of the two.

\subsection{The rewriting lemma}

Fix known agents $K$, a report $b$, and a completion $C^0$ at which $b$ is
profitable. By \cref{lem:prune}, let $F^0$ be the unknown agents' active bids there.
Let $x$ be the winner under $b$ at $C^0$. It exists, since otherwise
$u^D=0\le u^T$. Since $u^D>u^T\ge0$, and writing $\sigma_v(x)=v(x)/|x|^l$ for $i$'s true value of
$x$, which $v$ need not list,
\begin{equation}\label{eq:star}
p^0_x<\sigma_v(x).
\end{equation}

\begin{lemma}[Two branches]\label{lem:branches}
Either (Branch~1) $\sigma_b(x)>\sigma_v(x)$, or (Branch~2)
$\sigma_b(x)\le\sigma_v(x)$. In Branch~2, truth wins some bundle $s\ne x$ at
$C^0$, and
\begin{equation}\label{eq:dagger}
\sigma_b(s)<\sigma_v(s),\qquad \sigma_b(x)\le\sigma_v(x)<\sigma_v(s).
\end{equation}
\end{lemma}
\begin{proof}[Proof sketch]
The full proof is in \cref{app:degree}. By \eqref{eq:star}, truth's listed subset
$T\subseteq x$ with $v_T=v(x)$ clears, so truth wins some listed $s$ with
$\sigma_v(s)\ge\sigma_v(T)$; and $s\ne T$, since otherwise $u^T\ge u^D$, so $s$
scores strictly above $x$ under $v$. If $b$ did not lower $s$ below its true score,
then $s$, or a listed subset of it, would clear under $b$ and outrank $x$.
\end{proof}

Let the \emph{threshold} be $\sigma_t=\sigma_v(x)$ in Branch~1 and
$\sigma_t=\sigma_v(s)$ in Branch~2. The \emph{rewrite} $C^1$ of $C^0$ deletes the
unknown agents' active bids scoring below $\sigma_t$, and merges the remaining ones
by \cref{lem:mr} into a single bid $f^\dagger$ at a score $V$ above every score in
play, held by one unknown agent. (If none remain, $C^1$ only deletes.) The merge is
legitimate: every owner of a kept bid has no other bids. (Under $\Gph$ a phantom
scores below its owner's grant, so a kept phantom comes with its owner's grant.)

\begin{lemma}[Rewriting]\label{lem:rewriting}
Assume \cref{ass:main}. Suppose that, in the rewrite $C^1$, for every admissible
pair $(U,\tau)$, namely a bundle $U$ and a score $\tau$ not in play such that $U$
is disjoint from the goods of the active bids of $C^1$ above $\tau$, some unknown
agent can add one active bid $c=\bid{U}{\tau|U|^l}$ without changing those active
bids. Then for a suitable admissible $(U,\tau)$, the resulting completion has
$u^D<u^T$. So $b$ is unsafe.
\end{lemma}
\begin{proof}[Proof sketch]
The full proof is in \cref{app:degree}.
\begin{itemize}[nosep,leftmargin=*]
\item \emph{The rewrite does no harm.} By \eqref{eq:star} and \eqref{eq:dagger},
every active bid intersecting with the relevant bundle ($x$ in Branch~1, $s$ in Branch~2)
scores below $\sigma_t$. So $f^\dagger$ avoids that bundle, whose price-score stays
below $\sigma_t$. Every bundle that was blocked above $\sigma_t$ stays blocked,
since deletions below $\sigma_t$ change nothing above it (\cref{cor:frozen}) and
merging only raises price-scores.
\item \emph{Branch~1: price the raised winner above its value.} Take $U=x$ and
$\tau\in(\sigma_v(x),\sigma_b(x))$. Then $p_x=\tau$, the deviation still wins $x$,
and $u^D=v(x)-\tau|x|^l<0\le u^T$.
\item \emph{Branch~2: block everything the deviation can win.} Let $Y$ be the
bundles listed by $b$ with $0<\sigma_b(y)<\sigma_t$, and take $\rho\in(\max_Y\sigma_b,\sigma_t)$.
Let $U$ be $\bigcup Y$ minus the goods of the active bids above $\rho$, and let
$\tau=\rho$. Every $y\in Y$ is then blocked above its score, so $u^D=0$. Since
$\rho<\sigma_t$, truth still wins $s$ at a price below its value, so $u^T>0$.
\qedhere
\end{itemize}
\end{proof}

The lemma needs the adversary to be active at \emph{two} score levels: $f^\dagger$,
above $\sigma_t$, preserves the blocks already in place, and $c$ prices or blocks
the manipulator. If each agent may hold $e$ active bids at distinct levels, and
merging and insertion work as in \cref{lem:mr,lem:insert}, the same argument
suggests degree at least $n-\lceil2/e\rceil$. Under $\Gx$, $e=1$ (\cref{lem:prune}), so this
takes two unknown agents; \cref{sec:towards,sec:phantom} give an agent a second
active bid.

\subsection{The lower bound}

\begin{theorem}\label{thm:gxor}
Under \cref{ass:main}, for every $l\ge0$ and $n\ge3$,
$\ratdeg(\Gx)=n-2$. The lower bound places no restriction on how many bids the
known agents submit.
\end{theorem}
\begin{proof}
The upper bound is \cref{thm:upper}. For the lower bound, let $|K|=n-3$, so two
agents are unknown. In the rewrite, one of them holds $f^\dagger$ (if it exists)
and the other has no bids. By \cref{lem:insert}, the second can add
any admissible $c$ as a grant. So \cref{lem:rewriting} applies, and every
profitable report is unsafe. With fewer known agents, apply monotonicity in $k$.
\end{proof}

\section{Reaching Degree $n-1$: What May Change}\label{sec:towards}

The rewriting lemma names what $\Gx$ lacks: a second active bid per unknown agent.
We look for it in the setting of $\Gx$: individually rational menu mechanisms
without positive transfers, ranked by score, in which every price is set by the
score of a competing bid. Devices that reach degree $n-1$ by other means are
collected in \cref{app:nonmenu}.

\subsection{Payments cannot help}\label{sec:payrepl}

By \cref{lem:equiv}, among menu mechanisms with monotone menus, changing the menu
cannot change the degree. For $l>0$, even a payment rule that keeps (M1) but drops
(M2) cannot lift the allocation of $\Gx$, if it is individually rational and charges
nonnegative prices. (An individually rational menu mechanism with this allocation
must charge the critical prices, so \cref{lem:equiv} says nothing about other
payments.)

\begin{proposition}[Menus do not help $\Gx$]\label{prop:menu}
Let $l>0$ and $n\ge3$, and assume \cref{ass:main}. Keep the allocation of $\Gx$, let
a winner $i$ of $x$ pay $q_x(r_{-i})\ge0$, a function of $x$ and of the other
agents' reports only, and let losers pay $0$. If the mechanism is individually
rational, its RAT-degree is at most $n-2$.
\end{proposition}
\begin{proof}[Proof sketch]
Individual rationality caps every payment by the critical price of $\Gx$:
$q_x\le\theta_x$. In the instance (\cref{app:gloc}), a known agent's bid on
$\{a,c\}$ outscores all of $i$'s bids, and $i$ raises $\{b,c\}$ above $\{b\}$ but
keeps it below that bid. The raise matters only when the unknown agent's single
grant denies the known bid without intersecting with $\{b,c\}$; then $\theta_{bc}=0$, and the
deviation wins $\{b,c\}$ at price $0$ and gains $\xi-8>0$ whatever the menu.
\end{proof}

Under $\Gph$, one unknown agent punishes this deviation, with a grant on $\{a\}$
and a phantom on $\{c\}$ (\cref{app:gloc}). At $l=0$ no raise gains in this sense,
and whether some individually rational menu lifts $\Gx$ to $n-1$ is open.

So the allocation must change.

\subsection{Every bid active: $\Gloc$}\label{sec:gloc}

The simplest way to give an unknown agent several active bids is to let \emph{every}
bid set prices.

\begin{definition}[$\Gloc$]
For a bid $\beta$ of agent $j$, let
$p_\beta=\max\{\sigma(c):c\text{ a bid of an agent }\ne j,\ s_c\cap s_\beta\ne\emptyset\}$
(or $0$). Call $\beta$ \emph{eligible} if $\sigma(\beta)>p_\beta$. Each agent is
granted its highest-scoring eligible bid (if any) and pays $p_\beta|s_\beta|^l$.
\end{definition}

Two eligible bids of different agents cannot intersect, since each would have to outscore
the other, so the allocation is feasible. A bid's price depends only on the other
agents' bids that intersect with it, so prices are report-independent and monotone, and a
winner's price is below its value; with the argument of \cref{lem:reorder},
$\Gloc$ is a menu mechanism ranked by score, individually rational and without
positive transfers. On test profiles it satisfies (i) and (ii) of
\cref{sec:notvcg}, so no payment rule makes its allocation truthful
(\cref{cor:notvcg-ph}). Adding bids never lowers a price. The mechanism is polynomial,
and it is a fixed priority algorithm: a bid is eligible iff no earlier bid of another
agent intersects with it. For single-minded bidders it is truthful \cite{LOS02}.

\begin{proposition}\label{prop:gloc}
Under \cref{ass:main}, $\ratdeg(\Gloc)=n-1$ for XOR bidders. With $l=1/2$ its ratio
is at most $\min(m,\sqrt{nm})$, and at least $\lfloor m/2\rfloor(1-o(1))$ on
instances with $n=m-1$.
\end{proposition}

Every bid is active in $\Gloc$, so one unknown agent supplies both levels of the
rewriting argument (\cref{app:gloc}). The same activity is what ruins the ratio: a
chain of mutually blocking bids, each of which blocks only the next one, wastes
almost all goods.

The phantom of the next section gives each agent exactly one extra active bid,
caps the value that bid may block, and costs only a constant factor in the ratio
(\cref{thm:approx-ph}).

\section{Phantoms: The Mechanism $\Gph$}\label{sec:phantom}

\begin{definition}[$\Gph_\varepsilon$ and $\Gx$]\label{def:mech}
Fix $\varepsilon\ge0$. Given bids $B$, the \emph{run} processes $B$ in decreasing
score order and maintains the set of awarded goods, the set of served agents, and
at most one \emph{phantom} per agent. A bid $\beta$ of agent $j$ is treated as
follows.
\begin{itemize}[nosep,leftmargin=*]
\item If $j$ is unserved: $\beta$ is \emph{granted} if $s_\beta$ is disjoint from
the awarded goods and from every phantom, and \emph{denied} if not.
\item If $j$ is served (by its granted bid $g_j$) and has no phantom: $\beta$
becomes $j$'s \emph{phantom} if $s_\beta$ is disjoint from the awarded goods and
from every phantom, and $v_\beta\le\varepsilon\,v_{g_j}$; if not, $\beta$ is
\emph{skipped}.
\item If $j$ is served and already has a phantom, $\beta$ is skipped.
\end{itemize}
Granted bids and phantoms are \emph{active}; $\G(B)$ is the set of active bids.
A winner $i$ of bundle $x$ pays $\theta_x$: the least value at which a bid on $x$
would be granted in the run on $B$ with \emph{all of $i$'s bids deleted}. We write
$\Gph$ for $\Gph_\varepsilon$ with $\varepsilon>0$, and $\Gx=\Gph_0$. Since values
are positive, $\Gx$ has no phantoms.
\end{definition}

A phantom wins nothing and holds no goods, but blocks every later bid of other agents
that intersects with it, so its owner is active at two score levels. The cap
$v_\beta\le\varepsilon v_{g_j}$ bounds the welfare a phantom can block
(\cref{thm:approx-ph}).
$\Gx$ and $\Gph$ are polynomial, and they coincide on single-minded bidders.

\paragraph{Structure.} The results of \cref{sec:mechanisms} hold for $\Gph$, with
``active'' meaning granted or phantom (\cref{app:degree}). So $\Gph$ is a menu
mechanism ranked by score, with monotone critical prices, individually rational and
without positive transfers, and each unknown agent may be assumed to submit at most a
grant and a phantom. One more tool is new.

\begin{lemma}[Phantom insertion]\label{lem:insert-ph}
Let $C$, $U$ and $\tau$ be as in \cref{lem:insert}, and let $\varepsilon>0$. Suppose
an agent $a$ has a single bid, granted at a score above $\tau$ and with value at least
$\tau|U|^l/\varepsilon$. Then $a$'s additional bid $c=\bid{U}{\tau|U|^l}$ becomes its
phantom, the active bids above $\tau$ are unchanged, and $p_y\ge\tau$ for every bundle
$y$ intersecting with $U$.
\end{lemma}

As for \cref{lem:insert}, the proof (\cref{app:degree}) is (F1): the active bids
above $\tau$ are unchanged, so $c$ satisfies the phantom conditions at its turn.

\begin{corollary}[Not VCG-based]\label{cor:notvcg-ph}
For every $l\ge0$ and $\varepsilon>0$, no payment rule makes the allocation of
$\Gph_\varepsilon$ or of $\Gloc$ truthful. So these allocations are neither maximal in
range nor affine maximizers with positive weights, and these mechanisms have
RAT-degree at most $n-1$ under every payment rule.
\end{corollary}
\begin{proof}
Both allocations satisfy (i) and (ii) of \cref{sec:notvcg} on test profiles
(\cref{app:degree}), so \cref{prop:notruth,cor:notvcg} apply.
\end{proof}

In the instance of \cref{thm:upper}, a single unknown agent now punishes the
manipulation. It bids $\bid{\{c\}}{H}$ with $H>\max(12,9/\varepsilon)$, which is granted
first and denies $K_2$, and $\bid{\{b\}}{9}$, which becomes its phantom and prices
$\{b\}$ at $9$. Then $K_1$ is granted, truth wins $\{a\}$ at price $5$, so $u^T=5$, and
the deviation wins $\{b\}$ at price $9$, so $u^D=-1$.

\subsection{Degree $n-1$}

\begin{theorem}\label{thm:gph}
Under \cref{ass:main}, for every $l\ge0$, $\varepsilon>0$ and $n\ge2$,
$\ratdeg(\Gph_\varepsilon)=n-1$.
\end{theorem}
\begin{proof}
The upper bound holds because no payment rule makes the allocation of $\Gph$
truthful (\cref{cor:notvcg-ph}). For
the lower bound, let $|K|=n-2$, so one agent $a$ is unknown.
If $a$ has no active bid at or above $\sigma_t$, the rewrite leaves $a$ with
no bids, and $a$ adds $c$ as a grant.
Otherwise $a$ holds only $f^\dagger$, granted at the top score $V$. Choose
the value of $f^\dagger$ at least $\tau|U|^l/\varepsilon$, which is possible by
\cref{ass:main}(a). By \cref{lem:insert-ph}, $c$ becomes $a$'s phantom.
In both cases \cref{lem:rewriting} applies. Raising $V$ does not affect the choice of
$(U,\tau)$: by \cref{lem:mr}, every other bid keeps its status for every $V$ above
the scores in play.
\end{proof}

\subsection{Approximation}\label{sec:approx-ph}

\begin{theorem}\label{thm:approx-ph}
For $\Gph_\varepsilon$, $\OPT\le\sqrt{(2+\varepsilon^2)m}\cdot\ALG$, and the ratio
$\sqrt{(2+\varepsilon^2)m}\,(1-o(1))$ is attained.
\end{theorem}
\begin{proof}[Proof sketch]
The proof (\cref{app:approx}) extends the charging of \cref{thm:approx-xor}: a bid
denied only by a phantom $h$ is charged to its owner's grant $g$, and since
$v(h)\le\varepsilon v(g)$, Cauchy--Schwarz on $(\sqrt2,\varepsilon)$ gives the bound.
The tight family adds a phantom to that of \cref{thm:approx-xor}.
\end{proof}

So the last unit of RAT-degree costs only the factor $\sqrt{1+\varepsilon^2/2}$, which
tends to $1$ as $\varepsilon\to0$ (but is never $1$).

\section{Weak IIA and the Last Unit of Degree}\label{sec:axioms}

Characterization theorems explain why degree $n$ is so expensive: on rich domains
truthful mechanisms are affine maximizers \cite{Rob79}, so are truthful
combinatorial auctions under Arrow-type conditions \cite{LMN03,LMN07}, and with
public budgets they are VCG or dictatorial \cite{GL17,LG15}.

\begin{definition}[Axioms {\cite{LMN07}}]\label{def:axioms}
An allocation rule $f$ satisfies
\begin{itemize}[nosep,leftmargin=*]
\item \emph{weak IIA} if whenever $f(v)=A$ and $f(v')=A'\ne A$, some agent $j$ has
$v_j(A_j)\ne v'_j(A_j)$ or $v_j(A'_j)\ne v'_j(A'_j)$;
\item \emph{decisiveness} if, for all reports of the others, some report of $j$ wins
$M$ and the empty report wins nothing;
\item \emph{unanimity} if whenever each agent $j$ either reports nothing or is
single-minded with bundle $A_j$, with the $A_j$ pairwise disjoint, $f$ gives each
reporting agent $A_j$.
\end{itemize}
\end{definition}

Weak IIA is weaker than Arrow's IIA and than the IIA of \cite{LMN03}; unanimity is
Arrow's. \cite{LMN07} also require a \emph{dense range} (any two agents can
both receive nonempty bundles), which unanimity implies when $n,m\ge2$. With free disposal, XOR bids form the domain of \cite{LMN07}, so the
allocation of a truthful mechanism satisfying the three axioms maximizes
$\sum_jw_jv_j(A_j)$ for some weights $w_j>0$ \cite[Thm.~1]{LMN07} (an unpublished manuscript; we use it only as context, and none of our results depend on it); by
\cref{lem:lmn-hard}, no polynomial one has a polynomial ratio, unless P $=$ NP.

\begin{proposition}\label{prop:axioms}
Let $l>0$, or $l=0$ with bids of equal score ordered smaller bundle first.
\begin{enumerate}[label=(\alph*),nosep]
\item $\Gx$ satisfies weak IIA, decisiveness and unanimity.
\item $\Gloc$, and $\Gph_\varepsilon$ for every $\varepsilon>0$, satisfy decisiveness
and unanimity, and violate weak IIA, already with two agents and two goods.
\end{enumerate}
\end{proposition}

The proof is in \cref{app:axioms}. 
Note that \cite[Sec.~6]{LMN07} observe that the greedy rule of \cite{LOS02}, applied to
$k$-minded bidders, satisfies their requirements; \cref{prop:axioms}(a) proves
this for $\Gx$ on our domain. In $\Gx$, a bid that is not granted holds no
goods, so it can move the allocation only through its owner's own grant. In $\Gph$
and $\Gloc$ some such bids still block other agents (the phantom, and in $\Gloc$
every bid), and so move their allocation with no change in anyone's value. So the
second active bid of the rewriting lemma is what violates weak IIA.

Whether breaking weak IIA is necessary is open (\cref{sec:discussion,app:axioms}).

\section{The Degree--Welfare Frontier}\label{sec:frontier}

Let $R^*(d)$ be the best worst-case ratio of a deterministic mechanism, within a
given class, whose RAT-degree is at least $d$; $R^*$ is non-decreasing in $d$.

\subsection{Greedy mechanisms}\label{sec:greedy-frontier}

Borodin and Lucier~\cite{BL16} model greedy allocation as a \emph{priority
algorithm} over elementary bids $(i,s,v_s)$: it fixes an order on all possible bids
without looking at the input, and decides irrevocably, from the bids seen so far,
whether $s$ is $i$'s bundle. Ordering by a fixed score is such an algorithm; agents
are served XOR-style, as here.

\begin{theorem}[{\cite{BL16}, elementary-bids model}]\label{thm:BL}
Every truthful mechanism whose allocation is a priority algorithm over elementary
bids has approximation ratio at least $(1-\delta)\min(n,m)$, for every $\delta>0$.
\end{theorem}

The bound is attained by $\Gone$, a Vickrey auction over bids: it awards the
highest-value bid and charges the highest value among the other agents' bids. It is
maximal in range \cite[Prop.~3.1, p.~28]{NR07}, a fixed priority algorithm, and its
ratio is at most $\min(n,m)$, since $\OPT$ has at most $\min(n,m)$ bundles, each
worth at most the top bid.

\begin{theorem}\label{thm:separation}
Consider deterministic mechanisms whose allocation is a priority algorithm over
elementary bids.
\begin{enumerate}[label=(\alph*),nosep]
\item Every such mechanism of RAT-degree $n$ has ratio at least
$(1-\delta)\min(n,m)$ for every $\delta>0$, and $\Gone$ attains ratio at most
$\min(n,m)$.
\end{enumerate}
Under \cref{ass:main} and $l=1/2$:
\begin{enumerate}[label=(\alph*),nosep,start=2]
\item for every $\varepsilon>0$, $\Gph_\varepsilon$ is such a mechanism, with
RAT-degree $n-1$ and ratio exactly $\sqrt{(2+\varepsilon^2)m}\,(1-o(1))$;
\item $\Gx$ is such a mechanism, with RAT-degree $n-2$ and ratio exactly
$\sqrt{2m}\,(1-o(1))$.
\end{enumerate}
In particular, for $n\ge m$ the last unit of RAT-degree improves the best ratio
among greedy mechanisms from $(1-o(1))m$ to at most $\sqrt{2+\varepsilon^2}\,\sqrt m$,
a factor of about $\sqrt{m/2}$. For $\sqrt m<n<m$ the factor is about
$n/\sqrt{2m}$.
\end{theorem}
\begin{proof}
Part (a) is \cref{thm:BL} and the discussion of $\Gone$. Both $\Gph$ and $\Gx$ order
the bids by score and decide each bid irrevocably from the bids already seen, so
they are fixed priority algorithms; their degrees and ratios are
\cref{thm:gph,thm:gxor,thm:approx-ph,thm:approx-xor}.
\end{proof}

Below degree $n-1$, the frontier is flat for all polynomial mechanisms, up to an
$m^\eta$ factor (\cref{rem:flat}).

\subsection{Beyond greedy}\label{sec:beyond}

The best truthful polynomial mechanism we know outside the greedy class is partition
bundling \cite{HKMT04,DNS06}, with ratio $O(m/\sqrt{\log m})$: for $n\ge m$ it gains
only $\sqrt{\log m}$ over $\Gone$, while one unit of RAT-degree gains $\sqrt{m/2}$. For
$n\ge m$, a truthful polynomial mechanism with ratio $m^{1-c}$ cannot be a priority algorithm
(\cref{thm:BL}), satisfy the axioms (\cite{LMN07} and \cref{lem:lmn-hard}, unless P $=$ NP), be VCG-based (\cite{DSS15}, unless NP $\subseteq$ P/poly), or have
local prices (\cref{thm:local} below).

\paragraph{Local prices.}
In $\Gph$ the price of a bundle can depend on bids that do not intersect with it, through
cascades; in $\Gloc$ it cannot. Call a menu mechanism \emph{local} if agent $j$'s
menu price for a bundle $x$ depends only on the other agents' bids that \emph{intersect with}
$x$. We assume, as is standard, that losers pay $0$, that each agent receives a bundle
it bids on or nothing (\emph{exactness} \cite{LOS02}), and that ties in an agent's
choice are broken by a fixed order on bundles.

\begin{theorem}\label{thm:local}
Every deterministic truthful local mechanism for double-minded bidders has
unbounded approximation ratio, already with two agents and two goods.
\end{theorem}

The proof (\cref{app:frontier}) uses an agent who switches to a cheap alternative:
its bid on the good it gives up still prices that good out of the competitor's menu,
which by locality cannot react. VCG avoids this by charging opportunity cost.

\Cref{tab:landscape} (\cref{app:landscape}) summarizes the landscape.

\section{Discussion and Open Problems}\label{sec:discussion}

Below degree $n$, every polynomial mechanism has the same best ratio up to
$m^{\eta}$ (\cref{rem:flat}); for $n\ge\sqrt{2m}$, $\Gph$ attains it without VCG-based
design. The phantom that buys this last unit is a truthful low bid that an XOR
bidder submits anyway, the second active bid of the rewriting lemma, and what
violates weak IIA (\cref{prop:axioms}).

\textit{What the menu class excludes.} The degree counts every strictly harmful
completion, however small the loss (\cref{rem:neartie}). Within the class, for
monotone menus, it is a property of the allocation (\cref{lem:equiv}), which rules out the subsidy and the
volatile override of \cref{app:nonmenu}; \cref{app:res} records one unreasonable
device that the class admits. Pricing without the agent is essential: the blind
mechanism $\Gb$ has degree $0$ for $l>0$ (\cref{prop:blind}).

\textit{Robustness.} A bidder that splits into two identities escapes the
one-grant rule and is priced against its own bids, as in $\Gb$; VCG itself is not
false-name-proof \cite{YSM04}. Our lower bounds use unbounded values
(\cref{ass:main}(a)), and under $\Gph$ the adversary's value grows like
$1/\varepsilon$. Under a value cap, punishment needs more unknown agents and the
degree drops; for $\Gx$, computations on small instances suggest about $n/2$.

\textit{Open problems.}
(1)~Is there a deterministic truthful polynomial mechanism for general
multi-minded bidders, with one copy of each good, that is not VCG-based and has a
ratio bounded in $n$ and $m$? One with ratio $m^{1-c}$ for $n\ge m$? \Cref{sec:beyond} lists the
classes it must avoid.
(2)~Is breaking weak IIA necessary (\cref{sec:axioms})? Does \cref{prop:menu} hold
at $l=0$, and with negative prices?
(3)~With public budgets, no truthful, individually rational and Pareto-optimal
auction satisfies an anonymity condition \cite{GL13,GL17}. Does degree $n-1$
admit one?
(4)~An unconditional $\Omega(\sqrt m)$ bound for priority algorithms; the degrees
under bounded values, restricted languages and false names; removing
\cref{ass:main}(b).


\clearpage
\appendix
\crefalias{section}{appendix}
\crefalias{subsection}{subappendix}

\section{Proofs for Section~\ref{sec:model}}\label{app:model}

\begin{proof}[Proof of \cref{lem:menufacts}]
(a) Fix $r_{-i}$. If two reports gave $i$ the same bundle at different prices,
the report with the higher price would gain by switching; so the payment is a
function $\theta^i_x(r_{-i})$ of the bundle $x$ received. Set $\theta^i_x=\infty$
for bundles that no report of $i$ receives. Truthfulness says that each report
receives an item of the menu, including $\emptyset$, that maximizes $r(x)-\theta_x$;
away from ties this is the affordable bundle of largest utility, or nothing. The
utility ranking is monotone, including the condition on subsets.
(b) Under a truthful report, a granted bundle $x$ gives $v(x)-\theta_x>-\theta_\emptyset$,
and receiving nothing gives $-\theta_\emptyset$. The empty report is the truthful
report of an agent with no bundles, and it receives nothing. So truthful utility is
always nonnegative iff $\theta_\emptyset\le0$. The rest is the definition.
\end{proof}

\begin{proof}[Proof of \cref{lem:equiv}]
Fix $i$ and $r_{-i}$, and let $t_x=\theta_x-\theta_\emptyset\ge0$. Under a
single-bid report $\bid{x}{y}$, the bundles $z\not\supseteq x$ have $r(z)=0$ and are
not affordable, since $t_z\ge0$. The bundles $z\supseteq x$ have $r(z)=y$ and
$t_z\ge t_x$. If $y>t_x$, then $x$ is affordable, and it ranks at least as high as
every other affordable bundle, by the condition on subsets; ties go to $x$, by the tie
order. If $y\le t_x$, nothing is affordable. So $i$ receives $x$ iff $y>t_x$, and
$t_x=\inf\{y:\ i\text{ receives }x\text{ under }\bid{x}{y}\}$ is determined by the
allocation (with $\inf\emptyset=\infty$). The same holds for $\theta'$, so
$t'_x=t_x$; take $s=\theta'_\emptyset-\theta_\emptyset$. Receiving $x$ gives utility
$v(x)-t_x-\theta_\emptyset$ and receiving nothing gives $-\theta_\emptyset$. Since
$\theta_\emptyset$ depends only on $r_{-i}$, it is the same under $v$ and under $b$,
and it cancels in $u^D-u^T$.
\end{proof}

\section{Proofs for Sections~\ref{sec:mechanisms}, \ref{sec:degree} and~\ref{sec:phantom}}\label{app:degree}

\begin{proof}[Proof of \cref{lem:reorder}]
Part (a) holds by definition. For (b), until $i$'s first grant, $i$'s bids hold no
goods, so the run agrees with the run on $C$. By \cref{prop:price}, each of $i$'s
bids in score order is granted iff it clears. After the first grant, $i$'s remaining
bids are skipped. Part (c) follows because clearing under $v$ means $v(x)>\theta_x$.
For the last claim: $x$ is affordable under $r$ iff $r(x)>\theta_x$, that is, iff
$\sigma_r(x)>p_x(C)$. If an affordable $x$ is not listed by $r$, it contains a listed
$T$ with $r(T)=r(x)$; then $\theta_T\le\theta_x$, so $T$ is affordable, and
$\sigma_r(T)\ge\sigma_r(x)$, with ties going to $T$. So the top-scoring affordable
bundle is listed, and by (b) $i$ receives it, or nothing. Losers pay nothing, and by
(a) $\theta_x$ is a function of $x$ and $C$.
\end{proof}

\begin{proof}[Proof of \cref{lem:prune}]
Denied and skipped bids hold no goods and serve no agent. So by induction down the order both runs
make the same decision on every surviving bid. Since utilities depend only on
price-scores (\cref{lem:reorder}), both reports have the same utility before and
after the deletion.
\end{proof}

\begin{proof}[Proof of \cref{lem:insert}]
By (F1) the active bids above $\tau$ are unchanged, so at $c$'s turn $U$ is disjoint
from the awarded goods, and $a$ is unserved; so $c$ is granted.
\end{proof}

\begin{proof}[Proof of \cref{lem:insert-ph}]
By (F1) the active bids above $\tau$ are unchanged, so at $c$'s turn $U$ is disjoint
from the awarded goods and from every phantom. Agent $a$ is served and has no phantom,
and $v_c=\tau|U|^l$ satisfies the value condition, so $c$ becomes its phantom.
\end{proof}

\begin{proof}[Proof of \cref{prop:notruth}]
Let $T=\lambda2^l$, so that a bid on $\{a,b\}$ of value $T$ scores $\lambda$. Pick
$\delta,\zeta>0$ with $T>\delta+\zeta$ and $\zeta+2\delta<\lambda$, then $\xi$ with
$0<\xi<T-\delta-\zeta$ and $\zeta+2\delta+\xi<\lambda$, and let $w=\zeta+2\delta+\xi$.
By (i), the type $t_1=(v_{ab},v_b)=(T-\delta,\zeta)$ receives $\{b\}$. By (ii), the
type $t_2=(T+\delta,w)$ receives $\{a,b\}$, since $w<\lambda\le T$. Both lists are
irredundant: $T-\delta>\zeta$ and $T+\delta>w$. Given the others' reports, a truthful
mechanism charges depending only on $i$'s bundle, and adding the two incentive
constraints between $t_1$ and $t_2$ gives weak monotonicity \cite{BCLMNS06}:
$t_1(b)-t_1(ab)\ge t_2(b)-t_2(ab)$, that is, $w\le\zeta+2\delta$. This contradicts
the choice of $w$. Finally, $\Gb$ satisfies (i) and (ii): in case (i) $R$ blocks
$\{a,b\}$ and $\{b\}$ is granted, and in case (ii) $\{a,b\}$ is granted and blocks
$\{b\}$.
\end{proof}

The proof uses no ties and no unbounded values; at $l=0$ the score is the value
itself. The instance of Lehmann et al.\ is the case $l=1$, $\lambda=10$, $T=20$.

\begin{proof}[$\Gph$ and $\Gloc$ satisfy (i) and (ii) (\cref{cor:notvcg-ph})]
Under $\Gph$, the agent $R$ has a single bid and hence no phantom, and in case (ii)
$i$'s bid on $\{b\}$ intersects with awarded goods, so it is skipped, not a phantom. Under
$\Gloc$, $i$'s bid on $\{b\}$ intersects with no bid of another agent and is always eligible,
its bid on $\{a,b\}$ is eligible iff $\sigma_{ab}>\lambda$, and $i$ takes its
highest-scoring eligible bid.
\end{proof}

\begin{proof}[Proof of \cref{lem:branches}]
Let $T$ be a bundle listed by $v$ with $T\subseteq x$ and $v_T=v(x)$. Every active
bid that intersects with $T$ intersects with $x$, so $p^0_T\le p^0_x$, and $\sigma_v(T)\ge\sigma_v(x)>p^0_x$
by \eqref{eq:star}. So $T$ clears under $v$, and truth wins some listed $s$ with
$\sigma_v(s)\ge\sigma_v(T)$. If $s=T$, then
$u^T=v_T-p^0_T|T|^l\ge v(x)-p^0_x|x|^l=u^D$, which is impossible. So $s\ne T$, and by
\cref{ass:main}(b), $\sigma_v(s)>\sigma_v(T)\ge\sigma_v(x)$. Also $s\ne x$: if $v$
lists $x$, then $T=x$, since the list is irredundant. Now suppose, in Branch~2, that
$\sigma_b(s)\ge\sigma_v(s)$. Then $b(s)>0$, and $s$, or a bundle listed by $b$ inside
$s$ with the same value, clears under $b$ (as $p^0_s<\sigma_v(s)$) with a score of at
least $\sigma_v(s)>\sigma_v(x)\ge\sigma_b(x)$. It outranks $x$, contradicting that
$x$ is the winner under $b$.
\end{proof}

\paragraph{Transfer of \cref{sec:mechanisms} to $\Gph$.} In \cref{lem:freeze} each
decision now also depends on the phantoms and on the values of the grants, which are
determined earlier in the order. In \cref{lem:reorder}, $i$'s bids create no phantom
before its first grant, and afterwards its remaining bids, including its phantom,
affect only other agents. In \cref{lem:prune}, a phantom is the first skipped bid of
its agent that satisfies the phantom conditions, and deleted bids failed them; so each
unknown agent may be assumed to submit at most a grant and a phantom. \Cref{lem:mr}
is proved below for this run; every other bid keeps its status, phantom included.

We prove \cref{lem:mr} for the run of $\Gph_\varepsilon$ (\cref{def:mech}); $\Gx$ is the
case $\varepsilon=0$, which has no phantoms.

\begin{proof}[Proof of \cref{lem:mr} (merge and raise)]
By hypothesis, the owners of $F$ have no bids besides $F$. Let
$S=\bigcup_{f\in F}s_f$, let $C$ be the configuration, and let $C'$ be $C$ with $F$
replaced by $f^\dagger=\bid{S}{V|S|^l}$.

\emph{(1) No active bid of $C$ outside $F$ that scores above $\sigma(f)$ intersects with
$s_f$, for any $f\in F$.} If $f$ is a grant, then at its turn $s_f$ was disjoint
from the awarded goods and from every phantom. If $f$ is a phantom, the phantom
conditions say the same. The owner of $f$ has no other bids. In particular, no
active bid outside $F$ scoring above $\sigma^*$ intersects with $S$.

\emph{(2) Bids above $V$.} $C$ and $C'$ contain the same bids above $V$, because
$F$ and $f^\dagger$ score at most $V$. By \cref{lem:freeze}, these bids have the
same status in both runs.

\emph{(3) $f^\dagger$ is granted.} By (1) and (2), no active bid above $V$ intersects with
$S$, and the holder of $f^\dagger$ is unserved.

\emph{(4) Bids below $V$ outside $F$.} Proceed by induction down the order,
assuming that all earlier bids outside $F$ have the same status in both runs. Let
$\beta$ be the next such bid.
\begin{itemize}[nosep]
\item If $s_\beta$ is disjoint from $S$, its treatment depends only on goods and
phantoms outside $S$, and on whether its agent is served and at what value. By
induction all of these agree.
\item If $s_\beta$ intersects with some $s_f$, then in $C'$ it intersects with the awarded bundle $S$,
so it is not active: it is denied if its agent is unserved, and fails the phantom
conditions otherwise. In $C$ it is not active either. If
$\sigma(\beta)<\sigma(f)$, the active bid $f$ precedes it and intersects with it, and the
owner of $f$ is a different agent. If $\sigma(\beta)>\sigma(f)$, this is (1).
Whether $\beta$ is denied or skipped depends only on whether its agent is served,
which agrees by induction.
\end{itemize}

\emph{(5) Price-scores.} The active set changes only from $F$ to $f^\dagger$. A
bundle that does not intersect with $S$ keeps its price-score. A bundle that intersects with $S$ now
has price-score at least $V>\sigma^*$, which is larger than the score of every
removed bid that intersected with it.
\end{proof}

\begin{proof}[Proof of \cref{lem:rewriting} (rewriting)]
Throughout, $y$ ranges over the bundles listed by $b$, and $z$ over those listed by
$v$; only listed bundles can be won (\cref{lem:reorder}).
Let $F^0$ be the unknown agents' active bids at $C^0$. By \cref{lem:prune}, these
agents have no other bids. $C^1$ deletes the bids of $F^0$ that score below
$\sigma_t$ and merges the rest, $F^0_{\ge}$, into $f^\dagger$ at a score $V$ above
every score in play. Since a phantom scores below its owner's grant, every owner of
a bid in $F^0_{\ge}$ has all its bids in $F^0_{\ge}$, as \cref{lem:mr} requires;
and by (F2) the kept bids are still active after the deletions.
Two facts about $C^1$ are used repeatedly.

\emph{(R1) Blockers at or above $\sigma_t$ survive.} Suppose
$p^0_y\ge\mu\ge\sigma_t$, attained by an active bid $g$. If $g\notin F^0$, the
deletions (all below $\sigma_t$) do not affect $g$ (\cref{lem:freeze}), and by
\cref{lem:mr} the merge does not change its status. If $g\in F^0$, then $g$ has
been merged, $y$ intersects with $f^\dagger$, and $p^1_y\ge V>\mu$. Either way,
$p^1_y\ge\mu$, attained by a bid of score at least $\mu$.

\emph{(R2) Cheap bundles stay cheap.} Suppose every active bid of $C^0$ intersecting with a
bundle $z$ scores below $\sigma_t$. Then $F^0_{\ge}$ is disjoint from $z$, so
$f^\dagger$ is disjoint from $z$. The deletions leave the active bids at or above
$\sigma_t$ unchanged, and any bid whose status they change scores below the
deleted bid, hence below $\sigma_t$. The merge changes only bundles intersecting with
$f^\dagger$. So every active bid of $C^1$ intersecting with $z$ scores below $\sigma_t$, and
$p^1_z<\sigma_t$.

\emph{Branch 1} ($\sigma_t=\sigma_v(x)<\sigma_d=\sigma_b(x)$).
\begin{enumerate}[nosep,label=\emph{Step \arabic*.},leftmargin=*]
\item By \eqref{eq:star}, every active bid intersecting with $x$ scores at most
$p^0_x<\sigma_t$. By (R2), the same holds in $C^1$.
\item Choose $\tau\in(\sigma_t,\sigma_d)$ not in play, and $U=x$. This is
admissible: an active bid of $C^1$ above $\tau$ scores above $\sigma_t$, so it does
not intersect with $x$. After the insertion, $c$ is the top active bid intersecting with $x$, so
$p_x=\tau<\sigma_d$, and $x$ clears under $b$.
\item Let $\sigma_b(y)>\sigma_d$. At $C^0$, $y$ did not clear, because $x$ was the
winner, so $p^0_y\ge\sigma_b(y)>\sigma_t$. By (R1),
$p^1_y\ge\sigma_b(y)$, attained by a bid scoring above $\tau$, which the insertion
leaves unchanged (F1). So $y$ does not clear, and the deviation still wins $x$:
\[
u^D=v(x)-\tau|x|^l<v(x)-\sigma_v(x)|x|^l=0\le u^T.
\]
\end{enumerate}

\emph{Branch 2} ($\sigma_t=\sigma_v(s)$; by \eqref{eq:dagger},
$\sigma_b(x)<\sigma_t$ and $\sigma_b(s)<\sigma_t$).
\begin{enumerate}[nosep,label=\emph{Step \arabic*.},leftmargin=*]
\item Since $s$ clears under $v$ at $C^0$, every active bid intersecting with $s$ scores
below $\sigma_t$. By (R2), $p^1_s<\sigma_t$.
\item Let $\sigma_b(y)\ge\sigma_t$. Then $\sigma_b(y)>\sigma_b(x)$, so $y$ did not
clear at $C^0$, and $p^0_y\ge\sigma_b(y)\ge\sigma_t$. By (R1),
$p^1_y\ge\sigma_b(y)$, attained by a bid scoring at least $\sigma_t$.
\item Let $Y=\{y:0<\sigma_b(y)<\sigma_t\}$; it contains $x$. Choose
$\rho\in(\max_{y\in Y}\sigma_b(y),\sigma_t)$ not in play. Let $G$ be the set of
goods of active bids of $C^1$ scoring above $\rho$, and let
$U=(\bigcup_{y\in Y}y)\setminus G$. Insert $c=\bid{U}{\rho|U|^l}$ (nothing if
$U=\emptyset$). This is admissible by construction. Every $y\in Y$ now has
$p_y>\sigma_b(y)$: either $y$ intersects with $U$, so $p_y\ge\rho$; or $y\subseteq G$, so $y$
intersects with an active bid above $\rho$, which the insertion leaves unchanged.
\item Bundles with $\sigma_b(y)\ge\sigma_t$ remain blocked, since their blockers
score above $\rho$ (Step~2 and F1). So no bundle clears under $b$, and $u^D=0$.
\item The active bids intersecting with $s$ are those of $C^1$ above $\rho$ (which score below
$\sigma_t$, by Step~1), possibly $c$ (which scores $\rho<\sigma_t$), and bids below
$\rho$. So $p_s<\sigma_v(s)$, and $s$ clears under $v$. Every $z$ with
$\sigma_v(z)>\sigma_t$ did not clear at $C^0$, so $p^0_z\ge\sigma_v(z)>\sigma_t$,
and its blocker survives by (R1) and F1. Hence truth wins $s$, and
$u^T=v_s-p_s|s|^l>0=u^D$.
\end{enumerate}
The strict inequality $\rho<\sigma_t$ is what protects truth's winner: $U$ is
built from $i$'s bundles and will usually intersect with $s$.
\end{proof}

\begin{remark}[Where the argument needs its assumptions]
\cref{ass:main}(a) is used only to give $f^\dagger$ a large score and value. At
$\varepsilon=0$ the value condition in \cref{lem:insert-ph} fails, as it must:
\cref{thm:upper} shows that one unknown agent cannot punish under $\Gx$. The
lower-bound proofs do not use $l>0$. A simpler construction, in which one unknown
agent bids very high on the complement of a bundle and another installs a price
floor inside it, works only when the known agents submit single bids: a known bid
can be \emph{skipped} (as $K_1$ is in \cref{thm:upper}), and a skipped bid sets no
floor. The rewriting proof needs no hypothesis on the known agents.
\end{remark}

We close with two remarks: on what the degree measures, and on truthful mechanisms
that are not VCG-based.

\begin{remark}[Deterrence is lexicographic]\label{rem:neartie}
Degree $n-1$ means that every profitable manipulation risks a strict loss, not that
the loss is large. Let $g>0$ be small, let $i$ value $\{a\}$ at $10$ and $\{b\}$ at
$10+g$, and let one known agent bid $\bid{\{b\}}{10-g/10}$. Raising $\{a\}$ to
$10+2g$ gains $10-1.1g$ when no other agent bids. Under $\Gx$ and under every
$\Gph_\varepsilon$ it loses at most $3.1g$ at any completion: the known bid keeps
$p_b\ge10-g/10$, so truth's surplus on $\{b\}$ is at most $1.1g$, and the deviation
pays at most $2g$ more for $\{a\}$ than it is worth. So a version of the degree
that tolerated small losses would put both $\Gx$ and $\Gph$ at degree at most $1$
for $n\ge3$. What separates them is riskless versus risky manipulation, which is the
distinction the RAT-degree draws by design \cite[\S9]{HST25}.
\end{remark}

\begin{remark}[Serial dictatorship]\label{rem:sd}
A truthful mechanism need not be VCG-based. In \emph{serial dictatorship},
bidders in a fixed order each take their highest-value listed bundle
among the goods still available, and pay nothing. It is truthful, since a bidder's
report does not affect which goods remain for it. Let bidder~1 bid $\bid{M}{\eta}$
and bidder~2 bid $\bid{\{a\}}{x}$. Serial dictatorship gives $M$ to bidder~1 for every
$\eta,x>0$. So it is not maximal in range: giving $\{a\}$ to bidder~2, which it does
when bidder~1 reports nothing, is in its range and has higher welfare when $x>\eta$.
It is not an affine maximizer with positive weights either, since $\omega_2x$ would
eventually outweigh any constant. The same instance shows that its ratio is
unbounded.
\end{remark}

\section{Proofs for Section~\ref{sec:towards}}\label{app:gloc}

\begin{proof}[Proof of \cref{prop:menu}]
\emph{Individual rationality caps the menu.} Let $\theta_x$ be the critical price of
$\Gx$. By \cref{prop:price}, a type with the single bid $\bid{x}{y}$, $y>\theta_x$,
wins $x$. Its payment $q_x$ does not depend on $y$, so individual rationality gives
$q_x\le y$ for every $y>\theta_x$; that is, $q_x\le\theta_x$.

\emph{Instance.} Goods $\{a,b,c\}$. A known agent $K$ bids $\bid{\{a,c\}}{V}$ with
$V>8\cdot2^l$, so its score $\sigma_K=V/2^l$ exceeds $8$; $n-3$ further known agents
bid tiny values on fresh goods; one agent is unknown. Agent $i$ has $v_{\{b\}}=8$ and
$v_{\{b,c\}}=\xi$ with $8<\xi<8\cdot2^l$, an interval that is nonempty because $l>0$;
so $\{b\}$ outranks $\{b,c\}$. The deviation raises $\{b,c\}$ to $w$ with
$8\cdot2^l<w<V$, so that $\{b,c\}$ now outranks $\{b\}$ and still scores below
$\sigma_K$. (For example, $l=1$, $V=30$, $\xi=12$, $w=20$.) By \cref{lem:reorder},
both reports face the same price-scores $p$.

\emph{(i) $K$'s bid is granted.} Then $p_{bc}\ge\sigma_K$, so $\{b,c\}$ clears under
neither report. The two reports agree on $\{b\}$, so both win $\{b\}$ at the same
price $q_b$, or both win nothing. So $u^D=u^T$.

\emph{(ii) $K$'s bid is denied.} Then a granted bid scoring above $\sigma_K$ intersects with
$\{a,c\}$. It is not a fresh-good bid, so it belongs to the unknown agent, and by
the one-grant rule it is that agent's only grant $f$. If $f$ intersects with $\{b,c\}$, then
$p_{bc}>\sigma_K$, and the argument of (i) applies. Otherwise
$f\cap\{a,b,c\}=\{a\}$, no active bid contains $b$ or $c$, and $p_b=p_{bc}=0$. Truth
wins $\{b\}$, the deviation wins $\{b,c\}$ at price $q_{bc}\le\theta_{bc}=0$, and
\[
u^D=\xi>8\ge8-q_b=u^T.
\]
So the deviation is safe, and it is profitable at $f=\bid{\{a\}}{V'}$ with $V'>V$.
The known agents are $K$ and the $n-3$ fresh ones.
\end{proof}

The proof does not use \cref{lem:prune}, so the menu may read any of the other
agents' bids, including inactive ones. The instance of \cref{thm:upper} would not do:
there truth wins $\{a\}$ and the deviation wins $\{b\}$, and the free menu
$q\equiv0$ punishes that deviation ($u^T=10>8=u^D$). Here the deviation gains
$v_{bc}-\theta_{bc}-v_b=\xi-8>0$ whatever the menu. Under $\Gph$ one unknown agent
punishes it: a grant on $\{a\}$ above $\sigma_K$ and a phantom on $\{c\}$ at a score
$\tau\in(\xi/2^l,w/2^l)$ give $p_b=0$ and $p_{bc}=\tau$, so truth still wins $\{b\}$,
while the deviation pays $\tau2^l>\xi$ for $\{b,c\}$.

\begin{proof}[Proof of \cref{prop:gloc} ($\Gloc$)]
\emph{Lower bound.} Let $b$ be profitable at $C^0$ with winner $x$, so
$p^0_x<\sigma_v(x)$. Split as in \cref{lem:branches}, whose proof uses only
report-independent monotone prices and score-based selection. A single unknown agent $j$
adds one bid to its report.
\begin{itemize}[nosep]
\item In Branch~1, $j$ adds $\bid{x}{\tau|x|^l}$ with
$\tau\in(\sigma_v(x),\sigma_b(x))$. Then $p_x=\max(p^0_x,\tau)=\tau$. Every $y$
with $\sigma_b(y)>\sigma_b(x)$ had $p^0_y\ge\sigma_b(y)$, and prices only rise, so
$x$ still wins under $b$, at $u^D=v(x)-\tau|x|^l<0\le u^T$.
\item In Branch~2, with truth's winner $s$ and $\sigma_t=\sigma_v(s)$, let
$Y$ be the set of bundles $y$ listed by $b$ with $0<\sigma_b(y)<\sigma_t$, pick $\rho\in(\max_Y\sigma_b(y),\sigma_t)$, and
let $j$ add $\bid{\bigcup Y}{\rho|\bigcup Y|^l}$. Every $y\in Y$ now has
$p_y\ge\rho>\sigma_b(y)$. Bundles with $\sigma_b(y)\ge\sigma_t>\sigma_b(x)$ did not
clear and still do not. So $u^D=0$. Meanwhile $p_s=\max(p^0_s,\rho)<\sigma_t$ and
bundles above $s$ under $v$ stay blocked, so $u^T>0$.
\end{itemize}
Since the mechanism is not truthful (\cref{cor:notvcg-ph}), the degree is exactly
$n-1$.

\emph{Ratio.} The top-scoring bid is always eligible, so
$\ALG\ge v_{\mathrm{top}}\ge\sigma_{\mathrm{top}}$. By Cauchy--Schwarz,
$\OPT=\sum_o\sigma(o)\sqrt{|s_o|}\le\sigma_{\mathrm{top}}\sqrt{|\OPT|\cdot m}$ with
$|\OPT|\le\min(n,m)$, which gives $\min(m,\sqrt{nm})$. For the lower bound, take
goods $g_1,\dots,g_m$ and, for $k<m$, a distinct agent bidding
$\bid{\{g_k,g_{k+1}\}}{1-k\nu}$ for a small $\nu>0$. Only the first bid is
eligible, so $\ALG<1$, while $\OPT\ge\sum_{k\text{ odd}}(1-k\nu)$.
\end{proof}

\section{Approximation Proofs}\label{app:approx}

\begin{proof}[Proof of \cref{thm:approx-xor}]
\emph{Charging.} Charge each $o\in\OPT$ to a granted bid, according to what
happened at $o$'s turn in the run:
\begin{itemize}[nosep]
\item if $o$ was granted, charge it to itself;
\item if $o$ was \emph{skipped}, charge it to the granted bid $g$ of its own agent;
then $\sigma(g)\ge\sigma(o)$;
\item if $o$ was \emph{denied}, charge it to the first granted bid $g$ that intersects with
$s_o$; then $\sigma(g)\ge\sigma(o)$.
\end{itemize}
The classification must use $o$'s turn and not the final allocation, because a
skipped $o$ can later lose a good to a \emph{lower}-scoring bid.

\emph{Counting.} Let $O_g$ be the set of bids charged to $g$. The denial charges
are pairwise disjoint $\OPT$ bundles that intersect with $s_g$, so there are at most $|s_g|$
of them. The skip charges come from $g$'s own agent, which $\OPT$ serves at most
once. If $g\in\OPT$, then $O_g=\{g\}$. So $|O_g|\le|s_g|+1$.

\emph{Summation.} Using $v(o)\le\sigma(g)\sqrt{|s_o|}$, the disjointness of the
$\OPT$ bundles, and Cauchy--Schwarz,
\[
\sum_{o\in O_g}v(o)\le\sigma(g)\sqrt{|O_g|\cdot m}
\le v(g)\sqrt{m\cdot\tfrac{|s_g|+1}{|s_g|}}\le\sqrt{2m}\;v(g).
\]
Summing over $g$ gives the bound.

\emph{Tightness.} Take goods $\{x\}\cup A\cup B$ with $|A|=|B|=p$, so $m=2p+1$.
Agent~1 bids $\bid{\{x\}}{1}$ and $\bid{B}{\sqrt p(1-\delta)}$. Agent~2 bids
$\bid{\{x\}\cup A}{\sqrt{p+1}(1-2\delta)}$. The run grants $\{x\}$, skips agent~1's
bid on $B$, and denies agent~2's bid, so $\ALG=1$. On the other hand,
$\OPT\ge(\sqrt p+\sqrt{p+1})(1-2\delta)\to\sqrt{2m}\,(1-o(1))$.
\end{proof}

The surcharge over LOS is the ``$+1$'' skip charge. The factor $(|s_g|+1)/|s_g|$
equals $2$ only when the winner $g$ is a single good. The worst case is exactly the
tight family: a top-scoring singleton whose agent also holds a large, nearly
competitive bundle, while a competitor's bundle is blocked by the same good.

Lehmann et al.~\cite{LOS02} also note that $l=1$ gives ratio exactly $m$, and state
without proof that $l=1/2$ is the best exponent.

\begin{proof}[Proof of \cref{thm:approx-ph}]
Extend the charging. A bid $o\in\OPT$ that at its turn is denied and intersects with awarded
goods is charged as before, to a grant that intersects with it. A bid $o$ that is denied but
contains \emph{no} awarded good was denied by the phantom $h$ of some agent $k$; it is
charged to $k$'s granted bid $g_k$. Phantomized bids are skipped bids and are
charged as before. For a granted $g$ with phantom $h$, split its charges into the
old ones, $A$, and the phantom ones, $B$. Then:
\begin{itemize}[nosep]
\item $|A|\le|s_g|+1$, with $\sigma(o)\le\sigma(g)$ for $o\in A$;
\item the bundles in $B$ are disjoint and intersect with $s_h$, so $|B|\le|s_h|$, with
$\sigma(o)\le\sigma(h)$ for $o\in B$.
\end{itemize}
Let $m_A$ and $m_B$ be the total sizes of the bundles in $A$ and $B$. They are
disjoint $\OPT$ bundles, so $m_A+m_B\le m$. By Cauchy--Schwarz on each part and
$v(h)\le\varepsilon v(g)$,
\[
\begin{aligned}
\sum_{o\in A\cup B}v(o)&\le v(g)\sqrt{2m_A}+v(h)\sqrt{m_B}\\
&\le v(g)\big(\sqrt2\sqrt{m_A}+\varepsilon\sqrt{m_B}\big)
\le v(g)\sqrt{(2+\varepsilon^2)m},
\end{aligned}
\]
where the last step is Cauchy--Schwarz on $(\sqrt2,\varepsilon)\cdot(\sqrt{m_A},\sqrt{m_B})$.
Summing over $g$ gives the bound. The tight family, which adds a phantom and the
bids it blocks to the family of \cref{thm:approx-xor}, follows.
\end{proof}

\paragraph{The tight family for $\Gph$.}
Take goods $\{x\}\cup A\cup B\cup H$ with $|A|=|B|=p$ and $|H|=q$, so $m=2p+1+q$.
\begin{itemize}[nosep]
\item Agent~1 bids $\bid{\{x\}}{1}$, $\bid{B}{\sqrt p(1-\delta)}$ and
$\bid{H}{\varepsilon}$.
\item Agent~2 bids $\bid{\{x\}\cup A}{\sqrt{p+1}(1-2\delta)}$.
\item For each $h\in H$, a separate agent bids $\bid{\{h\}}{(\varepsilon/\sqrt q)(1-\delta)}$.
\end{itemize}
The run proceeds as follows.
\begin{itemize}[nosep]
\item Agent~1 is granted $\{x\}$.
\item Agent~1's bid on $B$ violates the value condition for $p$ large, so it is
merely skipped.
\item Agent~1's bid on $H$ (value $\varepsilon=\varepsilon\cdot1$) becomes its
phantom.
\item Agent~2 is denied on $x$, and the $q$ single-good agents are denied by the
phantom.
\end{itemize}
So $\ALG=1$, while
$\OPT\approx\sqrt p+\sqrt{p+1}+\varepsilon\sqrt q\approx\sqrt{2a}+\varepsilon\sqrt b$
with $a=2p+1$ and $b=q$. Taking $a/b=2/\varepsilon^2$ gives
$\OPT\approx\sqrt{(2+\varepsilon^2)m}$. Numerically,
$\OPT/(\ALG\sqrt m)$ is $1.5000$ at $\varepsilon=0.5$ and $1.7321$ at
$\varepsilon=1$ for $m\in\{200,2000,20000\}$; the proof does not rely on this.

\section{Material for Section~\ref{sec:frontier}}\label{app:frontier}

\begin{remark}[Below $n-1$ nothing more is buyable]\label{rem:flat}
Assume NP $\ne$ ZPP, let $n$ and $m$ be polynomially related, and take $R^*$ over
instances with $n$ agents and $m$ goods. LOS Thm.~2 \cite{LOS02} bounds every
polynomial \emph{algorithm} on single-minded bids, whatever its payment rule or
degree. Its reduction is from independent set, which is hard to approximate within
$N^{1-\eta}$ on graphs with $N$ vertices: the bidders are the vertices and the goods
the edges, so $N\ge\sqrt{2m}$ when every good is used. Applied with
$N=\lfloor\min(n,\sqrt{2m})\rfloor$, and padded with goods nobody bids on and agents
who report nothing, it gives the bound $\min(n,\sqrt{2m})^{1-\eta}$; polynomial
relatedness keeps the padded instance polynomial in $N$. (With $k$ copies of each
good the threshold is $m^{(1-\eta)/(k+1)}$ \cite[Thm.~4]{BGN03}.) Together with
$\Gone$ (degree $n$, ratio $\le n$) and $\Gph$ (degree $n-1$), for every $d\le n-1$
and $\varepsilon,\eta>0$, polynomial mechanisms have
$\min(n,\sqrt{2m})^{1-\eta}\le R^*(d)\le\min\big(n,\sqrt{(2+\varepsilon^2)m}\big)$.
So all degrees $0,\dots,n-1$ have the same best ratio up to an $m^{\eta}$ factor.
If $n\le\sqrt{2m}$, this holds at $d=n$ as well, since $\Gone$ has ratio at most $n$.
So the frontier can step only between $n-1$ and $n$, and only when $n>\sqrt{2m}$.
Among priority mechanisms it does
(\cref{thm:separation}); for general polynomial mechanisms this is the first open
problem of \cref{sec:discussion}.
\end{remark}

\paragraph{Local prices.} The idea: with a competitor
$\bid{\{a\}}{w}$, agent~1 wins $\{a\}$ with a tiny surplus. If it adds a cheap
alternative $\bid{\{c\}}{u}$, it switches to $\{c\}$. Its bid on $\{a\}$ still
prices $a$ out of the competitor's menu, which by locality cannot react to a bid
on $\{c\}$. So $a$ is wasted. VCG avoids this by charging the competitor the
agent's \emph{opportunity cost}, which depends on the bid on $\{c\}$.

\begin{proof}[Proof of \cref{thm:local} (local prices)]
Suppose the ratio is at most $R$. The goods are $\{a,c\}$. A truthful mechanism gives
each agent a bundle that maximizes its utility over its menu, and by exactness the
bundle is one the agent bids on, or nothing. So an agent's choice is the best of its
listed bundles and $\emptyset$ (at price $0$), with ties broken by the fixed order.
\begin{enumerate}[nosep,label=\emph{Step \arabic*.},leftmargin=*]
\item If agent~1 alone bids $\bid{\{c\}}{u}$, it must receive $\{c\}$ for every
$u>0$. So $u\ge\theta^1_c$ for every $u>0$: by locality, agent~1's price for $\{c\}$
is at most $0$ whenever no bid of agent~2 contains $c$.
\item In the profile $P(V,w)$, agent~1 bids $\bid{\{a\}}{V}$ and agent~2 bids
$\bid{\{a\}}{w}$. By locality, the prices for $\{a\}$ are $\theta^1_a=f(w)$ and
$\theta^2_a=g(V)$. The agents cannot both receive $a$, someone must, and if agent~1
does then $V\ge w/R$. Hence $w/R\le f(w)<\infty$. (If $f(w)=\infty$, agent~2 always
wins, which fails for $V>Rw$.)
\item Fix $w$ and let $V=f(w)+\zeta$ with $\zeta>0$. In $P(V,w)$, agent~1 receives
$\{a\}$, with utility $\zeta$, so agent~2 receives nothing.
\item In $P'$, agent~1 also bids $\bid{\{c\}}{2\zeta}$.
\begin{itemize}[nosep]
\item Agent~1's bids containing $a$ are unchanged, so agent~2's price for $\{a\}$ is
still $g(V)$. Its report is unchanged too, so it compares $\{a\}$ with $\emptyset$
exactly as in $P(V,w)$, and again receives nothing.
\item Agent~1's prices are $\theta^1_a=f(w)$ and $\theta^1_c\le0$, by Step~1 and
locality. It compares utility $\zeta$ for $\{a\}$ with at least $2\zeta$ for
$\{c\}$, and receives $\{c\}$.
\end{itemize}
\item So $\ALG=2\zeta$ while $\OPT\ge w$. As $\zeta\to0$ the ratio exceeds $R$.
\qedhere
\end{enumerate}
\end{proof}

\begin{remark}[Utility routing]\label{rem:util}
The \emph{utility-routed} version of $\Gloc$, in which each agent takes the eligible
bundle of largest reported utility, is local and truthful. By \cref{thm:local} its
ratio is unbounded: agent~1 bids $\bid{\{a\}}{V}$ and $\bid{\{c\}}{1}$, agent~2
bids $\bid{\{a\}}{V-\tfrac12}$, and agent~1 takes $\{c\}$ while agent~2 is
ineligible on $a$. The same modification of $\Gx$ is not even well defined. With
$l=1$, let $i$ bid $\bid{\{b\}}{6}$ and $\bid{\{a,c\}}{10}$, let agent~2 bid
$\bid{\{b\}}{5.9}$, and let agent~3 bid $\bid{\{a\}}{4}$. Then $i$'s menu sends it
to $\{a,c\}$, while agent~3's menu, computed on a run in which $i$ wins $\{b\}$,
prices $a$ at $0$, so $a$ is sold twice. The menus of $\Gx$ are mutually consistent
only under score routing.
\end{remark}

\section{The Landscape Table}\label{app:landscape}

\Cref{tab:landscape} collects the mechanisms and lower bounds discussed in
\cref{sec:frontier}.

\begin{table*}[t]
\caption{Deterministic polynomial mechanisms (VCG for reference). ``General'' means
arbitrary valuations given as XOR bid lists with free disposal, one copy of each good.
Lower bounds are for $n,m$ polynomially related. ``VCG-based'' refers to the
allocation: maximal in range (MIR), or an affine maximizer with positive weights. The
axioms are those of \cref{def:axioms}; ``single-m.''\ means single-minded. The
truthful rows, $\Gph$, $\Gloc$ and $\Gx$ are menu mechanisms (\cref{def:menu}); the
$\Gb$ row is not (\cref{app:nonmenu}).}
\label{tab:landscape}
\footnotesize
\begin{tabular}{@{}lllll@{}}
\toprule
mechanism (valuations) & RAT-degree & ratio & VCG-based? & class\\
\midrule
VCG (general; exp.\ time) & $n$ & $1$ & yes (full range) & axioms hold\\
partition bundling \cite{HKMT04,DNS06} & $n$ & $O(m/\sqrt{\log m})$ & yes (MIR) & ---\\
$\Gone$ (general) & $n$ & $\le\min(n,m)$ & yes (MIR) & priority\\
any truthful priority mechanism (general) & $n$ & $\ge(1-\delta)\min(n,m)$ \cite{BL16} & --- & priority\\
any MIR allocation (single-m.) & any & $\ge m^{1-\eta}$ \cite{DSS15}${}^{c}$ & yes (MIR) & ---\\
truthful + axioms (general) & $n$ & no poly ratio (\cref{lem:lmn-hard}) & weighted welfare max.~\cite[Thm.~1]{LMN07} & axioms hold\\
serial dictatorship (general) & $n$ & unbounded (\cref{rem:sd}) & no & priority\\
utility-routed $\Gloc$ (general) & $n$ & unbounded (\cref{thm:local}) & no & local\\
LOS greedy + critical (single-m.) & $n$ & $\sqrt m$ & no & priority\\
BGN \cite[Thm.~3]{BGN03} ($k$ copies${}^{f}$) & $n$ & $O(k\,m^{1/(k-2)})$ & no & ---\\
BG offline \cite[Thm.~6]{BG15} (multi-unit${}^{a}$) & $n$ & $O(r[(8B)^{\frac1{r-2}}-1])$ & no & ---\\
DNS \cite[Thm.~5.1]{DNS05} (complement-free${}^{b}$) & $n$ & $O(\sqrt m)$ & yes (MIR) & ---\\
\midrule
$\Gph_\varepsilon$ (general) & $n-1$ & $\sqrt{(2+\varepsilon^2)m}$, tight & \textbf{no} (\cref{cor:notvcg-ph}) & priority; all axioms but weak IIA\\
$\Gloc$ (general) & $n-1$ & $\le\min(m,\sqrt{nm})$ & no & priority, local; all axioms but weak IIA\\
$\Gx$ (general) & $n-2$ & $\sqrt{2m}$, tight & no & priority; axioms hold\\
$\Gb$ (general) & $0$${}^{d}$ & --- & no & priority; not menu\\
\midrule
any polynomial mechanism & any & $\ge\min(n,\sqrt{2m})^{1-\eta}$ \cite{LOS02}${}^{e}$ & --- & ---\\
\bottomrule
\end{tabular}

\smallskip\raggedright\footnotesize
${}^{a}$Each requested bundle uses at most a $1/r$ fraction of each item's supply;
$B$ is the total supply. The bound is undefined for $r\le2$, in particular for a
single copy of each good.
${}^{b}$Subadditive valuations, value queries; does not cover multi-minded bidders.
${}^{c}$For $n\ge m^{1-3\eta/4}$, unless NP $\subseteq$ P/poly. The bound is on the
allocation, so it holds at every RAT-degree.
${}^{d}$For $l>0$ (\cref{prop:blind}).
${}^{e}$If NP $\ne$ ZPP (\cref{rem:flat}). With $k$ copies of each good,
$m^{(1-\eta)/(k+1)}$ \cite[Thm.~4]{BGN03}.
${}^{f}$Each good has $k\ge3$ units and each bidder wants at most one unit of each good.
\end{table*}

\section{Proofs for Section~\ref{sec:axioms}}\label{app:axioms}

\begin{lemma}\label{lem:lmn-hard}
Let a polynomial mechanism have an allocation that, on single-minded reports,
maximizes $\sum_jw_jv_j(A_j)$ for some weights $w_j>0$. If it has ratio $c=\mathrm{poly}(n,m)$,
then P $=$ NP.
\end{lemma}
\begin{proof}
\emph{The weights are polynomially related.} If agents $j,j'$ report $\bid{M}{1}$ and
$\bid{M}{c+1}$ and the others report nothing, the ratio forces $j'$ to win, so
$w_j\le(c+1)w_{j'}$.

\emph{Estimating the weights.} On the same two-agent profile with values $1$ and $t$,
the winner switches at $t=w_j/w_{j'}\in[1/(c+1),c+1]$. Binary search with
$O(\log(cn))$ runs of the mechanism, each on a two-bid input, gives each ratio
$w_j/w_1$ to within a factor $1\pm\eta'$ with $\eta'=1/(4n)$.

\emph{Set packing.} Given sets $T_1,\dots,T_n\subseteq M$ and $C\ge2$, let agent $j$
report $\bid{T_j}{x_j}$ with $x_j=K/\hat w_j$, where $\hat w_j$ is the estimate of
$w_j/w_1$. Serving $j$, with any bundle containing $T_j$, contributes
$w_jx_j\in Kw_1[1-\eta',1+\eta']$ to the objective. A packing of $C$ sets is worth at
least $CKw_1(1-\eta')$, while serving at most $C-1$ agents is worth at most
$(C-1)Kw_1(1+\eta')$, which is smaller since $(2C-1)\eta'<1$. So the mechanism serves
at least $C$ agents, whose sets $T_j$ are then disjoint, iff such a packing exists.
Everything runs in polynomial time, and set packing is NP-hard, so P $=$ NP.
\end{proof}

\begin{proof}[Proof of \cref{prop:axioms}]
Reports are irredundant lists. Bids of equal score are ordered by size, smaller
first, and then by a fixed order on (owner, bundle) pairs; so the processing order
is one fixed total order on triples (score, owner, bundle), the same in every
profile.

\emph{Weak IIA for $\Gx$.} Let $f(v)=A$ and $f(v')=A'\ne A$, and suppose that every
agent $j$ has $v_j(A_j)=v'_j(A_j)$ and $v_j(A'_j)=v'_j(A'_j)$. A \emph{grant} is a
pair $(j,S)$; the grants of a run are its allocation. If $(j,S)$ is a grant of both
runs, then $S$ is listed by $v_j$ and by $v'_j$, with listed values
$v_j(S)=v'_j(S)$, so it has the same position in both orders. Among the grants of one
run that are not grants of the other, let $g=(j,S)$ come first in the order; by
symmetry, $g$ is a grant of the run on $v$. The two runs make the same grants before
$g$'s position. So in the run on $v'$, at that position, $S$ is disjoint from the
awarded goods and $j$ is unserved, as in the run on $v$. Since $A_j=S$, also
$v'_j(S)=v_j(S)$.
\begin{itemize}[nosep]
\item If $v'_j$ lists $S$, its bid on $S$ has the same value and the same position,
and it is granted in the run on $v'$ too. This contradicts the choice of $g$.
\item Otherwise $v'_j$ lists some $T\subsetneq S$ with $v'_T=v'_j(S)=v_S$. Its score
is at least that of $S$, and strictly larger if $l>0$; at $l=0$, the smaller bundle
$T$ comes first. So $T$ precedes $g$'s position, and at its turn the awarded goods
are a subset of those at $g$'s turn, which miss $S\supseteq T$, and $j$ is unserved.
So $(j,T)$ is a grant of the run on $v'$, but not of the run on $v$, where $j$'s grant
is $S$. It precedes $g$, contradicting the choice of $g$.
\end{itemize}
Hence $A=A'$.

\emph{Decisiveness.} A bid on $M$ with a large enough value scores above every other
bid. Under $\Gx$ and $\Gph$ it is processed first and granted; under $\Gloc$ it is
eligible, and it is its owner's only bid. The empty report wins nothing.

\emph{Unanimity.} Let each reporting agent bid only $\bid{A_j}{\alpha_j}$, with the
$A_j$ pairwise disjoint. Under $\Gx$ and $\Gph$ every bid is granted, and no agent
has a second bid that could become a phantom. Under $\Gloc$ no bid of another agent
intersects with $A_j$, so every bid is eligible and granted.

\emph{$\Gph$ and $\Gloc$ violate weak IIA.} Goods $\{a,b\}$, any $l$, and
$\varepsilon\ge0.06$ for $\Gph$. In $v$, agent $j$ bids $\bid{\{a\}}{100}$ and
$\bid{\{b\}}{6}$, and agent $k$ bids $\bid{\{b\}}{5}$.
\begin{itemize}[nosep]
\item Under $\Gph$, $j$ is granted $\{a\}$; its bid on $\{b\}$ becomes its phantom,
since $\{b\}$ is free and $6\le\varepsilon\cdot100$; and $k$'s bid intersects with the phantom
and is denied. So $j$ gets $\{a\}$ and $k$ nothing.
\item Under $\Gloc$, $j$'s two bids are eligible ($6>5$), and $j$ takes $\{a\}$; $k$'s
bid is not eligible ($5<6$). So $j$ gets $\{a\}$ and $k$ nothing.
\end{itemize}
In $v'$, $j$'s bid on $\{b\}$ is $4$ instead. Under $\Gph$, $k$'s bid on $\{b\}$ now
comes first and is granted, and $j$'s bid on $\{b\}$ intersects with awarded goods and is
skipped. Under $\Gloc$, $k$'s bid is eligible ($5>4$). In both, $j$ gets $\{a\}$ and
$k$ gets $\{b\}$. No agent's value for either allocation changed: $j$ values $\{a\}$ at
$100$ under both reports. (For $\varepsilon<0.06$, multiply the three values on
$\{b\}$ by $\varepsilon/0.06$.)
\end{proof}

\paragraph{Open: is breaking weak IIA necessary?} Must every individually rational
menu mechanism without positive transfers that satisfies the three axioms and has a
polynomial ratio have degree at most $n-2$? Outside the menu class it need not (the
subsidy of \cref{app:nonmenu} keeps the allocation of $\Gx$), and \cref{prop:menu}
settles the allocation of $\Gx$ when $l>0$. The proof of \cite{LMN07} uses
truthfulness only through weak monotonicity and downward stability
\cite[Prop.~1]{LMN07}; the question is how much of this survives at degree $n-1$.

\section{Mechanisms Set Aside}\label{app:nonmenu}

This appendix collects the mechanisms we set aside: the blind mechanism, which is
natural but not a menu mechanism, and three devices that we regard as unreasonable.
In short:
\begin{itemize}[nosep]
\item \emph{The blind mechanism} $\Gb$ prices a bidder against its own bids, which
violates (M1); for $l>0$ its RAT-degree is $0$ (\cref{prop:blind}).
\item \emph{Subsidies} (M1) and \emph{volatile overrides} (M2) reach degree $n-1$
cheaply (\cref{app:subsidy}).
\item \emph{Instructions}, in which a bid of one agent dictates another agent's
menu, satisfy (M1) and (M2); we record them only as a theoretical possibility
(\cref{app:res}).
\end{itemize}

\subsection{The blind mechanism}\label{app:truthful}

$\Gb$ runs greedy on all bids regardless of ownership, and charges each granted bid
its critical value: the least value at which that bid would still be granted with
\emph{all other bids present, including the bidder's own}.

Lehmann et al.~\cite{LOS02} call an auctioneer who ignores bid ownership
\emph{blind}. Telling the auctioneer who owns which bid ``would allow him \dots\ to
avoid making the payment for a bid depend on another bid from the same player'', and
one ``could also require the auctioneer does not grant more than one bid from each
bidder''.

\begin{proposition}[Self-competition]\label{prop:blind}
For every $l>0$,
\[
\ratdeg(\Gb)=0.
\]
\end{proposition}
\begin{proof}
Let $i$ value $\{b\}$ at $v_b$ and $\{a,b\}$ at $v_{ab}$, where
$v_b<v_{ab}<v_b\,2^l$; so the list is irredundant, and the bundle $\{a,b\}$ has the
lower score (for example, $l=1$, $v_b=9$ and $v_{ab}=10$ give scores $9$ and $5$).
The manipulation withdraws the bid on $\{a,b\}$.

\emph{Under truth, the $\{a,b\}$-bid is never granted.} If the $\{b\}$-bid is
granted, it blocks the $\{a,b\}$-bid. If the $\{b\}$-bid is denied, then a granted
bid holding $b$ outranks it, and hence also outranks and blocks the $\{a,b\}$-bid.

\emph{It only raises the price of $\{b\}$.} Let $C$ be the other agents' bids and
$\pi(B)$ the highest score of a granted bid in $B$ that contains $b$. The critical
value of the $\{b\}$-bid is $\pi(C\cup\{\beta_{ab}\})$ under truth and $\pi(C)$
under the manipulation. Grants scoring above $\sigma(\beta_{ab})$ agree in the two
runs. If $\beta_{ab}$ is denied, the two runs coincide. If $\beta_{ab}$ is granted,
it contains $b$, so $\pi(C\cup\{\beta_{ab}\})\ge\sigma(\beta_{ab})$, while every
grant in $C$ below that score contributes less. So
$\pi(C\cup\{\beta_{ab}\})\ge\pi(C)$.

Hence $u^D\ge u^T$ at every completion. With no other bids, truth pays
$\sigma(\beta_{ab})>0$, while the manipulation pays $0$. For the numbers above,
utility rises from $4$ to $9$ at $l=1$. No knowledge was used.
\end{proof}

At $l=0$ an irredundant list orders nested bundles by value, so the larger bundle
comes first, and the argument above does not apply; we do not know the degree of
$\Gb$ at $l=0$. Under $\Gb$, truthfully revealing a bundle you cannot win is strictly
costly, because the mechanism charges you against yourself. The obvious fix is to
price each winning bid without its owner's bids but keep the blind allocation. This
violates individual rationality, because OR semantics can force a bidder to take two
bundles and pay for both.

\begin{remark}[The obvious fix to $\Gb$ breaks individual rationality]\label{rem:Gor}
Let $\Gor$ keep the blind allocation but price each winning bid on the run without
\emph{any} of its owner's bids. Then an agent may be granted several bundles and
pay for each separately. Take $l=1$. Agent $A_1$ bids $\bid{\{a\}}{10.5}$ and
$\bid{\{b\}}{9}$, and $A_2$ bids $\bid{\{a,b\}}{20}$, of score $10$. $A_1$ wins
both singletons, and against $A_2$ alone each is priced at $10$. So a truthful $A_1$
pays $20$ for goods it values at $v(\{a,b\})=10.5$ (and even an additive bidder,
who values them at $19.5$, loses). The failure is that OR semantics \emph{compel} a
grant the agent would decline, and bundle a forced loss with a voluntary gain. Under
$\Gx$ the same instance gives $A_1$ utility $+0.5$.
\end{remark}

\begin{remark}[Welfare against the blind mechanism]
Take $l=1$. Agent $A_1$ bids $\bid{\{a\}}{100}$ and $\bid{\{b\}}{9}$, and $A_2$
bids $\bid{\{a,b\}}{20}$ and $\bid{\{b\}}{5}$. Blind greedy gives $A_1$ both goods,
worth $100$ to an XOR bidder ($109$ to an additive one). $\Gx$ gives $b$ to $A_2$,
for welfare $105$, which is optimal under XOR semantics. Additive bidders would have
to list the union $\{a,b\}$ explicitly, and the size normalization then discounts it.
\end{remark}

\subsection{Subsidies and volatile overrides}\label{app:subsidy}

Two further devices show why the menu class matters. We only sketch them; neither is
used elsewhere.
\begin{itemize}[leftmargin=*]
\item \emph{Subsidy.} Fix $\varepsilon\in(0,1)$ and an injective polynomial-time map
$h$ from reports to $(0,1)$. Pay every agent $j$, winner or loser,
$\varepsilon h(r_j)$ if the other agents submit an even number of bids in total, and
$\varepsilon(1-h(r_j))$ otherwise. Added to $\Gx$, this keeps the allocation, its
ratio $\sqrt{2m}$ and individual rationality, and raises the degree to $n-1$. With
$n-2$ known agents, the unknown agent bids on $M$ above everything in play, so that
$i$ wins nothing under any report, and adds a tiny bid if needed to fix the parity
that favors $h$ of the truthful report. A loser's payment then depends on its own
report, which violates (M1). The discontinuity goes both ways: a rebate of
$\varepsilon$ to every agent whose report contains a bid of value below
$\varepsilon/2$ drops the degree of $\Gx$ to $0$.
\item \emph{Volatile override.} In the style of the volatile priority rules of
\cite{HST25}, a top bid that exceeds the total value of all other bids may encode,
in its low-order digits, an instruction $(j,S,c)$: grant $S$ to agent $j$ iff a code
of $j$'s report equals $c$, and grant nothing else. On other profiles the mechanism
runs $\Gx$. With zero prices for instructed bundles and critical prices otherwise,
this satisfies (M1), is individually rational, makes no positive transfers, has
ratio at most $\sqrt{2m}$ for $l=1/2$, and has degree $n-1$; like $\Gph$, it
violates only weak IIA among the axioms. It violates (M2): changing $j$'s value for a
bundle other than $S$ leaves $j$'s menu unchanged, but changes $j$'s bundle.
\end{itemize}
Both devices read individual digits of the reports, which Hartman et al.\ regard as
unnatural \cite{HST25}.

\subsection{Instructions: an unreasonable menu mechanism}\label{app:res}

The menu class restricts what a menu may depend on (M1) and how the agent's bundle
is chosen from it (M2), but not who shapes the menu. The following device lets one
agent dictate another agent's menu. It is a menu mechanism, but we regard it as
unreasonable, like the volatile override: the instruction is a message about another
agent rather than a bid, and the price it installs is set by the instructing agent
rather than by any competing bid. It is not used elsewhere.

\begin{remark}[Reservations]\label{rem:res}
In a variant of $\Gx$, a granted bid that is the first grant of any agent other than
$j$ may carry an instruction $(j,x,\tau)$, with $x$ disjoint from its bundle and no
larger than it, and $\tau\ge0$ below its score times $|x|^l$. From then on, every
bid that intersects with $x$ is blocked, except $j$'s bid on $x$, which is granted iff its
value exceeds $\tau$. This is a priority algorithm and a menu mechanism ranked by score
(prices are critical values computed without the agent), individually rational and
without positive transfers. For $l=1/2$ its ratio is at most $\sqrt{3m}$, since the
welfare lost on $x$ is charged to the instructing bid. An unknown agent bidding on
$M\setminus x$ makes $i$ face only $x$ at price $\tau$, so every report that changes
the value of some bundle of size at most $m/2$ is unsafe with $n-2$ known agents.
\end{remark}

The reservation charges $j$ a price that is the score of no bid. In $\Gx$, $\Gph$ and
$\Gloc$, every price is the score of an active bid of another agent intersecting with the
bundle, times $|x|^l$; call such menus \emph{grounded}. Under grounding, an unknown
agent can shape a menu only through its own active bids, so the richness of the
menus it can impose is governed by how many active bids it may hold, as in
\cref{lem:rewriting}. VCG-based mechanisms are not grounded (Clarke prices are
externalities), so we leave grounding informal. The phantom gives each agent exactly
one extra active bid and keeps the menus grounded.

Two questions remain. Within grounded menu mechanisms, is a second active bid per
agent, as the phantom provides, necessary for degree $n-1$? And does the reservation
device also punish misreports confined to bundles larger than $m/2$, so that it
reaches degree $n-1$ at ratio $O(\sqrt m)$?

\end{document}